\documentclass[11pt,a4paper]{amsart}
\usepackage[headings]{fullpage}
\usepackage{amsmath,amssymb}
\numberwithin{equation}{section}

\theoremstyle{plain}
\newtheorem*{mainthm}{Main Theorem}
\newtheorem{lemma}{Lemma}[section]
\newtheorem{proposition}[lemma]{Proposition}

\newcommand{\BC}{\mathbb{C}}
\newcommand{\one}{\mathbf{1}}
\newcommand{\lone}{\lambda_{\mathrm{one}}}
\newcommand{\lcen}{\lambda_{\mathrm{cen}}}
\DeclareMathOperator{\Tr}{Tr}

\title[The maximum purity conjecture for APPT states]
  {The Maximum Purity Conjecture\\ for Absolutely PPT States}
\author{Anh T. Tran}
\address{Department of Mathematical Sciences, The University of Texas at Dallas,
Richardson, TX 75080, USA}
\email{att140830@utdallas.edu}

\begin{document}
\allowdisplaybreaks
\raggedbottom

\begin{abstract}
A bipartite state is absolutely PPT if every unitary conjugate
has positive partial transpose. The maximum purity conjecture of
Ahiable, Kothakonda, and Winter asserts that the maximum of
$\Tr(\rho^2)$ over all absolutely PPT states $\rho$ is attained
at one of two prescribed spectra.

We prove that for $2\le m\le n$ and $n>2$ the conjecture fails
on $\BC^m\otimes\BC^n$ if and only if $m\ge10$ and
\[
 \min\left\{\frac{262m-729}{5m},\,28+\frac{570}{m}\right\}
 \le n\le\frac{m(m-2)(m+4)}{4(m-3)} .
\]
For each such pair $(m,n)$, we construct an absolutely PPT state
with three distinct eigenvalues and purity greater than that of
either candidate. In all other cases, the maximizing spectrum is
unique and every maximizer is absolutely separable.
\end{abstract}
\maketitle

\section{Introduction and main result}

We consider $m\times n$ systems with $2\le m\le n$ and $n>2$. Put $d=mn$.

A matrix $M$ is \emph{Hermitian} if $M=M^*$, where $M^*$ denotes
the conjugate transpose. A state $\rho$ on $\BC^m\otimes\BC^n$ is a
Hermitian positive semidefinite matrix of trace one. It is
\emph{separable} if it is a convex combination of product states
$\rho_A\otimes\rho_B$, where $\rho_A$ and $\rho_B$ are states on
the two factors.

Fix an orthonormal basis in each factor.
The \emph{partial transpose} on the second factor is the linear
map defined by $(A\otimes B)^\Gamma=A\otimes B^\top$, where $B^\top$
denotes the transpose of $B$. A state $\rho$ has \emph{positive partial
transpose} (PPT) if $\rho^\Gamma$ is positive semidefinite.
It is \emph{absolutely PPT} (APPT) if every unitary conjugate is PPT
and \emph{absolutely separable} (AS) if every unitary conjugate is
separable. Every AS state is APPT since every separable state is PPT.

The \emph{ordered spectrum} $\lambda(\rho)=(\lambda_1,\ldots,\lambda_d)$
lists the eigenvalues of $\rho$ in nonincreasing order, with multiplicity.
States with the same spectrum are unitarily conjugate, so we may speak
of \emph{AS spectra} and \emph{APPT spectra}. Write $a^{[r]}$ for $r$ copies
of $a$, with $a^{[0]}$ empty.

The \emph{purity} of $\rho$ is $\Tr(\rho^2)=\sum_j\lambda_j^2$.
For $z=(z_1,\ldots,z_d)$ with $z_i\ge0$ for all $i$ and
$\sum_i z_i>0$, define the purity after normalization by
\[
 P(z)=\frac{\sum_j z_j^2}{(\sum_j z_j)^2}.
\]
Thus $P$ is invariant under positive rescaling and
$P(\lambda(\rho))=\Tr(\rho^2)$.

\subsection{The conjecture}
Jivulescu, Lupa, Nechita, and Reeb
\cite[Definition~7.1 and Remark~7.4]{JLNR} defined a polytope of
ordered spectra by the inequality
\[
 \sum_{j=1}^{m-1}(\lambda_j-\lambda_{d-j})\le2\lambda_d .
\]
They proved that every state with spectrum in this polytope is
APPT \cite[Theorem~7.2]{JLNR}. In fact, every such state is AS
\cite[Theorem~C]{Purity}.

Ahiable, Kothakonda, and Winter
\cite[Definition~6.1 and Theorem~6.2]{AKW} described the same
\emph{inner polytope} using diagonal dominance. Let
$i_*=\lceil(m-1)n/2\rceil$. The two candidate spectra are
\[
 \lone=\frac{(3,1^{[d-1]})}{d+2},\qquad
 \lcen=\frac{\big((m+1)^{[i_*]},(m-1)^{[d-i_*]}\big)}{(m-1)d+2i_*}.
\]
Both satisfy the defining inequality with equality. By
\cite[Theorem~6.3 and Corollary~6.4]{AKW}, the maximum purity
on the inner polytope is
\[
 P_{\mathrm{inn}}(m,n)=\max\{P(\lone),P(\lcen)\}.
\]
The \emph{maximum purity conjecture} of Ahiable, Kothakonda, and
Winter \cite[Conjecture~6.7]{AKW} asserts that the maximum purity
over all APPT states equals $P_{\mathrm{inn}}(m,n)$. Since both
candidates are APPT spectra, this is equivalent to the bound
$P(\lambda)\le P_{\mathrm{inn}}(m,n)$ for every APPT spectrum
$\lambda$.

For $m=2$ and $m=3$, the conjecture follows from the results
recalled in Section~\ref{sec:previous}. For $m\ge4$, the author
proved that $\lcen$ is the unique maximizing ordered APPT spectrum
whenever
$n\ge2m^2-4$ for even $m$ or $n\ge2m^2-m-4$ for odd $m$
\cite[Theorem~A]{Purity}. The same paper gives counterexamples at
$n=4m-2$ and $n=4m$ for every $m\ge10$ \cite[Theorem~B]{Purity}.

\subsection{Main result}
We determine exactly when the conjecture holds. In every such
case we also prove uniqueness of the maximizing ordered spectrum.

\begin{samepage}
\begin{mainthm}
Let $2\le m\le n$ and $n>2$. The maximum purity conjecture
fails if and only if $m\ge10$ and
\[
 \boxed{\min\left\{\frac{262m-729}{5m},\,28+\frac{570}{m}\right\}
 \le n\le\frac{m(m-2)(m+4)}{4(m-3)}} .
\]
When it holds, the unique maximizing ordered spectrum for both AS and
APPT states is $\lone$ if $m\ge3$ and $d<4m^2-9$, and $\lcen$ otherwise.
\end{mainthm}
\end{samepage}

For fixed $m$, the integers $n$ for which the conjecture fails
form the \emph{exceptional interval}. It is empty for $m\le9$.
For $m\ge10$ we write this interval as $n_0(m)\le n<N_m$, where
\[
 n_0(m)=
 \begin{cases}
 \lceil(262m-729)/(5m)\rceil & (10\le m\le29),\\
 28+\lceil570/m\rceil & (30\le m\le41),\\
 m & (m\ge42),
 \end{cases}
 \qquad
 N_m=1+\left\lfloor\frac{m(m-2)(m+4)}{4(m-3)}\right\rfloor .
\]
The first expression in the minimum is smaller for $10\le m\le29$
and the second for $m\ge30$. For $m\ge42$, the condition $n\ge m$
already implies $n\ge28+570/m$.

For example, $n_0(10)=38$ and $N_{10}=41$, so the exceptional
interval for $m=10$ consists of $38,39,40$. For square systems
the conjecture holds exactly when $3\le m=n\le41$.

Throughout the exceptional interval we construct APPT spectra with
purity strictly greater than $P_{\mathrm{inn}}(m,n)$. The exact
maximum APPT purity in this interval remains open.

The theorem also answers a question from \cite[Section~8]{Purity}.
For fixed $m\ge4$, the least integer $N$ such that $\lcen$ is the
unique maximizing ordered APPT spectrum for every $n\ge N$ is
\[
 N=\begin{cases}
 4m-\lfloor9/m\rfloor & (4\le m\le9),\\
 N_m & (m\ge10).
 \end{cases}
\]
Indeed, for $4\le m\le9$ the condition $mn\ge4m^2-9$ is equivalent
to $n\ge4m-\lfloor9/m\rfloor$. For $m\ge10$, the exceptional
interval contains $4m$ and $\lcen$ has greater purity than $\lone$
for every $n\ge4m$ (Section~\ref{sec:ranges}). Thus $\lcen$ is the
unique maximizing ordered APPT spectrum for $n\ge N_m$, whereas
our example at $n=N_m-1$ has purity strictly greater than $P(\lcen)$.

\subsection{Known results for $m=2$ and $m=3$}
\label{sec:previous}
For $m=2$, the AS and APPT states coincide \cite{Johnston}.
Song and Chen \cite[Corollary~11(iv) and its proof]{SC} showed that
every maximizing ordered spectrum is proportional to
$(3^{[i]},1^{[2n-i]})$ for some $i$.

To determine $i$, we use an identity valid for all $m$. It also
explains the choice of $i_*$ in $\lcen$ and the parity correction
in Section~\ref{sec:ranges}. For each integer $i$ between $0$ and $d$,
the vector $z=((m+1)^{[i]},(m-1)^{[d-i]})$ satisfies
\begin{equation}\label{eq:two-values}
 d-\frac{1}{P(z)}
 =\frac{4i(d-i)}{(m-1)^2d+4mi}
 =\frac nm-\frac{(2i-(m-1)n)^2}{(m-1)^2d+4mi}.
\end{equation}
Maximizing $P(z)$ amounts to minimizing the last fraction.
As a function of a real variable $i$, this fraction decreases
up to $(m-1)n/2$ and increases thereafter. If $(m-1)n$ is odd,
the two nearest integers give the same numerator, and the larger
integer gives the larger denominator. Thus $i_*$ uniquely maximizes
purity in this family. In particular, for $m=2$ the unique maximizing
ordered APPT spectrum is $\lcen$, with $i_*=\lceil n/2\rceil$.

For $m=3$, the unique maximizing ordered APPT spectrum
is $\lone$ for $3\le n\le8$ and $\lcen$ for $n\ge9$
\cite[Theorem~A and Corollary~1.1]{Qutrit}.

\subsection{Outline of the proof}\label{sec:outline}
For $m\ge4$ we prove uniqueness outside the exceptional interval
and construct counterexamples inside it. Both candidates are AS
spectra, so it suffices to prove the Main Theorem
for APPT spectra.

To describe the head--tail reduction, set
\[
 p=\binom m2,\qquad q=\binom{m+1}2,\qquad \ell=d-p-q=d-m^2.
\]
We call the first $p$ entries of an ordered spectrum $\lambda$
the \emph{head} and the last $q$ entries the \emph{tail}.
The $\ell$ entries between them form the \emph{middle block}.
Deleting this block and normalizing the remaining $m^2$ entries
gives the \emph{head--tail reduction} of $\lambda$. By Hildebrand's
criterion, $\lambda$ is APPT if and only if its reduction is APPT
on $\BC^m\otimes\BC^m$.

The reduction can change the purity. At a maximizer, each middle
entry equals either the largest tail entry $\lambda_{d-q+1}$ or
the smallest head entry $\lambda_p$ (Section~\ref{sec:endpoint}).

Fix the head and tail of an ordered APPT spectrum $\lambda$.
Taking all components of the test vector equal to one in Hildebrand's
criterion shows that the tail sum is at least the head sum. Thus
$\lambda_{d-q+1}>0$. Let $c=(\lambda_p+\lambda_{d-q+1})/2$.
Choosing the middle entries from the two endpoints gives an
arithmetic progression of possible sums of all $d$ entries before
normalization, with step $\lambda_p-\lambda_{d-q+1}$.
By Proposition~\ref{prop:lift}, we need only test
$P\le P_{\mathrm{inn}}(m,n)$ at a sum nearest to
$c/P_{\mathrm{inn}}(m,n)$. If two sums are equally close and one
gives equality, then so does the other.

Dividing all entries by $c$ changes the two endpoints to
$1\pm\delta$, where
$\delta=(\lambda_p-\lambda_{d-q+1})/(\lambda_p+\lambda_{d-q+1})$.
The same comparison of the head and tail sums gives
$p(1+\delta)\le q(1-\delta)$, hence $0\le\delta\le1/m$.
In this scaling, the following family connects the two candidates.
For $0\le\delta\le1/m$ and integers $p\le i\le d-q$, put
\begin{equation}\label{eq:family}
 w_\delta(i)=\big(1+\delta+2t,(1+\delta)^{[i-1]},(1-\delta)^{[d-i]}\big),
 \qquad t=\frac{1-m\delta}{1-(m-2)\delta}.
\end{equation}
Since $p\le(m-1)n/2\le d-q$, the index $i_*=\lceil(m-1)n/2\rceil$
is admissible. Normalizing $w_0(i)$ gives $\lone$ for every $i$,
and normalizing $w_{1/m}(i_*)$ gives $\lcen$.
For $0<\delta<1/m$, exactly $i$ entries exceed the minimum.
In this case $w_\delta(i)$ is $2\delta$ times the vector in
\cite[Eq.~(4.3) and Proposition~4.3]{Purity} with parameter $1/(1-t)$.

For fixed $\delta$, the first entry of $w_\delta(i)$ is as large
as Hildebrand's criterion allows in this scaling. For $m\ge10$,
the comparison of $P(w_\delta(i))$ with $P(\lcen)$ in
Section~\ref{sec:crossings} explains the formula for $N_m-1$,
the last integer in the exceptional interval.
To prove optimality of $\lcen$ for $n\ge N_m$, we must also bound
the purity of spectra outside this family. Section~\ref{sec:rows}
does so for $m\ge17$ by estimating the first row of the array of
coefficients in \eqref{eq:pur-test}.

In the remaining dimensions outside the exceptional interval,
Section~\ref{sec:range} reduces the problem to spectra with a
constant tail. Averaging the smallest head entries then bounds the
contribution of the middle block in terms of the head alone. We
prove the required estimate for the head (Proposition~\ref{prop:heads})
in Appendix~\ref{sec:heads}.

Section~\ref{sec:large} constructs counterexamples throughout the
exceptional interval. For $4m\le n<N_m$ we choose $i$ in
\eqref{eq:family} so that the sum of the entries is as close as
possible to $1/P_{\mathrm{inn}}(m,n)$.
For $n_0(m)\le n<4m$ it suffices to construct one example at
$n=n_0(m)$ and increase the multiplicity of its smallest
eigenvalue. At $n=n_0(m)$ we use \eqref{eq:family} for
$10\le m\le29$ and a spectrum with fewer than $p$ entries above
the minimum for $m\ge30$.
Section~\ref{sec:conclusion} completes the proof.

\section{Head--tail reduction and purity}

Henceforth we assume $4\le m\le n$ and use the block lengths
$p$, $\ell$ and $q$ defined in Section~\ref{sec:outline}.
We write $\one$ for the vector of ones and
$w^\downarrow$ for the nonincreasing rearrangement of $w$.
For real vectors we use the Euclidean inner product and the
$\ell_r$ norm
\[
 \langle u,v\rangle=\sum_i u_i v_i,\qquad
 \|x\|_r=\left(\sum_i |x_i|^r\right)^{1/r}\qquad(1\le r<\infty).
\]
In particular, if $x$ has nonnegative entries, then
$\|x\|_1=\sum_i x_i$ and $\|x\|_2^2=\sum_i x_i^2$.
For a real number $s$, put
$s_+=\max\{s,0\}$.

\subsection{Comparing the two candidates}\label{sec:ranges}

The formula for $\lone$ and \eqref{eq:two-values} at $i=i_*$
give the identities \cite[Lemma~3.2]{Purity}
\begin{equation}\label{eq:candidates}
 d-\frac1{P(\lone)}=4-\frac{36}{d+8},\qquad
 d-\frac1{P(\lcen)}=\frac nm-\varepsilon,
\end{equation}
where $\varepsilon=0$ if $(m-1)n$ is even and
$\varepsilon=1/[m((m^2-1)n+2)]$ otherwise.

Write $P_{\mathrm{inn}}=P_{\mathrm{inn}}(m,n)$. Since
$r\mapsto d-1/r$ is strictly increasing for $r>0$, we have
\[
 g:=d-\frac1{P_{\mathrm{inn}}}
   =\max\left\{4-\frac{36}{d+8},\,\frac nm-\varepsilon\right\}.
\]

Put $f(d)=d/m^2-4+36/(d+8)$. By \eqref{eq:candidates},
$P(\lone)>P(\lcen)$ exactly when $f(d)<\varepsilon$.
The convex function $f$ is negative at both ends of $[m^2,4m^2-10]$.
For $d\ge4m^2-9$ it increases and exceeds the parity correction, since
\[
 f(4m^2-9)=\frac9{m^2(4m^2-1)}>
 \frac1{(m^2-1)(4m^2-9)}\ge\varepsilon .
\]
Thus $\lcen$ has larger purity exactly when $d\ge4m^2-9$.
For $m\ge10$ the first such $n$ is $4m$, and $n_0(m)<4m<N_m$.
Indeed, $4m-(262m-729)/(5m)$ is increasing
for $m\ge10$ and exceeds $2$ at $m=10$, while the upper bound
in the Main Theorem equals
$4m+m(m-4)(m-10)/[4(m-3)]$.

Outside the exceptional interval, we distinguish two ranges.
The candidate of greater purity is $\lone$ in the \emph{lower range}
and $\lcen$ in the \emph{upper range}. For $4\le m\le9$ these ranges
are $d<4m^2-9$ and $d\ge4m^2-9$, respectively. For $m\ge10$
they are $n<n_0(m)$ and $n\ge N_m$.

\subsection{Hildebrand's criterion and the endpoint condition}\label{sec:endpoint}
Let $z_1\ge\cdots\ge z_d\ge0$ with $z_1>0$.
For $u\in\mathbb R^m$ with $u_i\ge0$ for all $i$, form two lists
of products $u_i u_j$, one for $i<j$ and the other for $i\le j$.
By Hildebrand's criterion
\cite{Hildebrand}, the normalized vector $z/(\one^\top z)$ is an
APPT spectrum if and only if, for every such $u$,
\[
 \big\langle(z_1,\ldots,z_p),(u_i u_j)_{i<j}^\downarrow\big\rangle
 \le
 \big\langle(z_d,\ldots,z_{d-q+1}),(u_i u_j)_{i\le j}^\downarrow\big\rangle .
\]
Thus the largest products are paired with the largest head entries
and the smallest tail entries. Neither side involves any middle entry,
and scaling $z$ multiplies both sides by the same factor. Hence an
ordered spectrum is APPT if and only if its head--tail reduction
is APPT on $\BC^m\otimes\BC^m$.

Given an ordered $m\times m$ APPT spectrum $\mu$, we can reverse
this reduction. Insert after $\mu_p$ any nonincreasing block of
$\ell$ entries from $[\mu_{p+1},\mu_p]$. We call the resulting
vector and its positive multiples \emph{lifts} of $\mu$.
Normalizing any lift gives an $m\times n$ APPT spectrum.

For each $u$, Hildebrand's inequality is linear in the ordered
spectrum. Thus the ordered APPT spectra form a compact convex
subset of the probability simplex. Since $P(\lambda)=\|\lambda\|_2^2$
is strictly convex on this set, every maximizer is an extreme point.
Ahiable, Kothakonda, and Winter \cite[Theorem~5.13(2)]{AKW} proved
that every such extreme point satisfies the \emph{endpoint condition}
\[
 \lambda_i\in\{\lambda_p,\lambda_{d-q+1}\}\qquad(p<i\le d-q).
\]
We call a lift satisfying this condition an \emph{endpoint lift}.
Since every maximizer is the normalization of an endpoint lift,
it suffices to test the bound and its equality condition on such lifts.

To prove the bound and uniqueness together, we call a normalized
endpoint lift a \emph{counterexample} if it differs from the
candidate of greater purity and has purity at least $P_{\mathrm{inn}}$.
This includes a possible tie at the maximum. The counterexamples
constructed in Section~\ref{sec:large} all have purity strictly
greater than $P_{\mathrm{inn}}$.

\subsection{Choosing the middle entries}
Fix the head and tail before normalization. If the endpoints
are distinct, an endpoint lift is determined by the number of
middle entries equal to the larger endpoint. We show that a
single choice suffices to test the purity bound.

Recall that $d-g=1/P_{\mathrm{inn}}$. For $w$ in the domain
of $P$, put
\[
 4\mathcal G(w)=\|w\|_2^2-P_{\mathrm{inn}}(\one^\top w)^2
              =(\one^\top w)^2\big(P(w)-P_{\mathrm{inn}}\big).
\]
Thus $P(w)\le P_{\mathrm{inn}}$ if and only if $\mathcal G(w)\le0$.
To see how the middle entries affect $\mathcal G(w)$, complete
the square about any $c\in\mathbb R$ to obtain
\begin{equation}\label{eq:lift-error}
 4\mathcal G(w)=\|w-c\one\|_2^2-gc^2
       -\frac{\big(\one^\top w-(d-g)c\big)^2}{d-g}.
\end{equation}

\begin{samepage}
\begin{proposition}\label{prop:lift}
Fix the head and tail before normalization. Write $c+r$ for the
smallest head entry and $c-r$ for the largest tail entry, with
$r\ge0$. Every maximizer of $\mathcal G$ among all lifts with
this head and tail is an endpoint lift. Among endpoint lifts,
the maximizers are exactly those for which $\one^\top w$ is
closest to $(d-g)c=c/P_{\mathrm{inn}}$. If this number lies
between the smallest and largest attainable sums, each maximizer
satisfies
\[
 4\mathcal G(w)\ge \|w-c\one\|_2^2-gc^2-\frac{r^2}{d-g}.
\]
\end{proposition}
\end{samepage}
\begin{proof}
We may vary each middle entry in $[c-r,c+r]$ and reorder the
entries afterwards. With the other entries fixed, $4\mathcal G(w)$
is a quadratic with leading coefficient $1-P_{\mathrm{inn}}>0$,
since both candidates have more than one positive entry. Thus every
maximizer uses only endpoints.

For an endpoint lift, each middle entry contributes $r^2$ to
$\|w-c\one\|_2^2$. Only the last square in \eqref{eq:lift-error}
varies, so the nearest sums maximize $\mathcal G$. The possible
sums form an arithmetic progression with step $2r$. If $(d-g)c$
lies between its extremes, a nearest sum differs from $(d-g)c$
by at most $r$. The bound follows from \eqref{eq:lift-error}.
\end{proof}

An endpoint lift with a nearest sum maximizes $\mathcal G$
and need not maximize $P$. If it satisfies the purity bound, so does every lift with
the same head and tail. Equality can then occur only at a nearest
sum. Two equally close sums give the same value of $\mathcal G$,
so either both give equality or neither does.

\subsection{Scaling the head and tail}\label{sec:scaled}
Let $\lambda$ be a normalized endpoint lift. If the endpoints are
distinct, let $j$ be the number of middle entries equal to
$\lambda_p$. Set $j=0$ if the endpoints coincide.

Taking $u=\one$ in Hildebrand's criterion shows that the tail sum
is at least the head sum. Thus $\lambda_{d-q+1}>0$. We scale the
largest tail entry to one and write
\[
 z=\frac{\lambda}{\lambda_{d-q+1}}=
 \big(\underbrace{1+2x_1,\ldots,1+2x_p}_{\text{head}},\,
 \underbrace{(1+2x_p)^{[j]},1^{[\ell-j]}}_{\text{middle}},\,
 \underbrace{1-2y_q,\ldots,1-2y_1}_{\text{tail}}\big).
\]
Write $x=(x_1,\ldots,x_p)$ and $y=(y_1,\ldots,y_q)$ for the
vectors of head and tail parameters, respectively. Both vectors
have nonnegative entries in nonincreasing order. We index the
tail from the end, so $1-2y_1$ is the smallest entry of $z$ and
$y_q=0$. The tail is constant exactly when $y=0$. The two
endpoints are now $1$ and $1+2x_p$.

Substituting $z$ into Hildebrand's inequality and using
$\sum_{i\le j}u_i u_j-\sum_{i<j}u_i u_j=\|u\|_2^2$ gives
\begin{equation}\label{eq:weighted}
 \big\langle x,(u_i u_j)_{i<j}^\downarrow\big\rangle+
 \big\langle y,(u_i u_j)_{i\le j}^\downarrow\big\rangle
 \le \tfrac12\|u\|_2^2 \qquad(u_i\ge0\text{ for all }i).
\end{equation}
In one $m\times m$ array place the entries of $x$ strictly above
the diagonal. In a second array place those of $y$ on or above
the diagonal. Write $x_{ij}$ and $y_{ij}$ for the assigned entries.
By the rearrangement inequality, \eqref{eq:weighted} holds if and
only if every independent choice of the two assignments satisfies
\begin{equation}\label{eq:test}
 2\sum_{i<j}x_{ij}u_iu_j+2\sum_{i\le j}y_{ij}u_iu_j
 \le \|u\|_2^2\qquad (u_i\ge0\text{ for all }i).
\end{equation}
Indeed, for fixed $u$ we maximize each sum by pairing the
largest entries with the largest products.

Testing \eqref{eq:weighted} on vectors of zeros and ones gives
the head--tail inequalities. For $1\le k\le m$, put $p_k=\binom{k}{2}$ and $q_k=\binom{k+1}{2}$,
so $p_m=p$ and $q_m=q$. Taking $u=(1^{[k]},0^{[m-k]})$ in
\eqref{eq:weighted} gives
\begin{equation}\label{eq:scalar}
 \sum_{i=1}^{p_k}x_i+\sum_{j=1}^{q_k}y_j\le k/2
 \qquad(1\le k\le m).
\end{equation}
Since $q_k-p_k=k$, \eqref{eq:scalar} is equivalent for $k\ge2$
to the head--tail inequality \cite[Lemma~2.2]{Purity}
\[
 \sum_{i=1}^{p_k}z_i\le\sum_{j=d-q_k+1}^{d}z_j .
\]
The cases $k=1$ and $k=m$ of \eqref{eq:scalar} give $y_1\le1/2$
and $p x_p\le\|x\|_1+\|y\|_1\le m/2$, respectively. In particular,
$x_p\le1/(m-1)$.

The partial sums of $y$ satisfy
\begin{equation}\label{eq:tail-partial}
 \sum_{i=1}^s y_i\le\sqrt{s/2}\qquad(1\le s\le q).
\end{equation}
Take $k=\lfloor\sqrt{2s}\rfloor$, so $1\le k\le m$.
If $s\le q_k$, then \eqref{eq:scalar} bounds the sum by
$k/2\le\sqrt{s/2}$. If $s>q_k$, the first $s$ entries have
mean at most that of the first $q_k$ entries, since $y$ is
nonincreasing. By \eqref{eq:scalar}, this mean is at most
$k/(2q_k)=1/(k+1)<1/\sqrt{2s}$, which gives the same bound.

\subsection{Purity of an endpoint lift}\label{sec:blocks}
\begin{samepage}
For $z$ as in Section~\ref{sec:scaled},
\[
 \frac{z-\one}{2}=
 \big(\underbrace{x_1,\ldots,x_p}_{\text{head}},\,
      \underbrace{(x_p)^{[j]},0^{[\ell-j]}}_{\text{middle}},\,
      \underbrace{-y_q,\ldots,-y_1}_{\text{tail}}\big).
\]
Let $X$ be the sum of these entries and $Q$ the sum of their squares.
Both $x$ and $y$ have nonnegative entries, so the three blocks give
\begin{equation}\label{eq:xq}
 \begin{alignedat}{2}
 X&=\sum_{i=1}^d\frac{z_i-1}{2}
   &\quad&=\|x\|_1+j x_p-\|y\|_1,\\
 Q&=\sum_{i=1}^d\left(\frac{z_i-1}{2}\right)^2
   &\quad&=\|x\|_2^2+j x_p^2+\|y\|_2^2.
 \end{alignedat}
\end{equation}
\end{samepage}
Since $\one^\top z=d+2X$ and $\|z\|_2^2=d+4X+4Q$, the purity is
\[
 P(z)=\frac{\|z\|_2^2}{(\one^\top z)^2}
     =\frac{d+4X+4Q}{(d+2X)^2}.
\]
For $\lone$ the scaled lift is $(3,1^{[d-1]})$, so $X=Q=1$.
Clearing denominators yields
\begin{equation}\label{eq:one}
 P(z)\le P(\lone)\quad\Longleftrightarrow\quad
 Q\le\Theta_d(X):=1+\frac{6(X-1)}{d+2}
                    +\frac{(d+8)(X-1)^2}{(d+2)^2}.
\end{equation}
If the tail is constant, then $y=0$ and all entries of
$(z-\one)/2$ are nonnegative. Hence $X\ge0$ and $Q\le X^2$.
For $0\le X\le1$ we have
\[
 Q\le X^2\le X\le\Theta_d(X),
\]
where the last inequality follows from $6/(d+2)<1$. Equality
throughout requires $X=1$ and exactly one nonzero entry of
$(z-\one)/2$.
Thus a lift with constant tail and $X\le1$ satisfies
$P(z)\le P(\lone)\le P_{\mathrm{inn}}$, with equality throughout
only if it normalizes to $\lone$. Every counterexample with
constant tail therefore has $X>1$.
For fixed $X>1$, $\Theta_d(X)$ decreases strictly with $d$.
We will use this fact in Sections~\ref{sec:range} and~\ref{sec:large}.

\subsection{Varying the center}\label{sec:centers}
In the scaling of Section~\ref{sec:scaled}, the midpoint of the
endpoints is $1+x_p$. In Section~\ref{sec:averaging} we replace
the smallest entries of $x$ by their mean $a$. The new midpoint
is $1+a$, so we need a bound for the original lift at this same
center. For this purpose we let $a$ vary and put
\[
 w=\frac{z}{1+a},\qquad \delta=\frac{a}{1+a},\qquad
 K(a)=\frac{Q-aX}{(1+a)^2}\qquad(0\le a\le1/(m-1)).
\]
The endpoints of $w$ are symmetric about $1$ exactly when
$a=x_p$. In this case they are $1\pm\delta$ and we recover
the scaling of Section~\ref{sec:outline}, since
$\delta=x_p/(1+x_p)
=(\lambda_p-\lambda_{d-q+1})/(\lambda_p+\lambda_{d-q+1})$.

For every $a$ in the stated range, $\|w-\one\|_2^2=d\delta^2+4K(a)$.
Taking $c=1$ in \eqref{eq:lift-error} gives
\[
 4\mathcal G(w)=4K(a)+d\delta^2-g-
 \frac{(\one^\top w-(d-g))^2}{d-g}.
\]
If $P(z)\ge P_{\mathrm{inn}}$, then $\mathcal G(w)\ge0$, so
$4K(a)+d\delta^2\ge g$. Comparing the left side with each term
in the maximum defining $g$ gives
\begin{equation}\label{eq:free-slope}
 \begin{aligned}
 K(a)&\ge U_d(\delta):=1-\frac9{d+8}-\frac{d\delta^2}4,\\
 K(a)&\ge nJ-\varepsilon/4,\qquad J=\frac{1-m^2\delta^2}{4m}.
 \end{aligned}
\end{equation}

To see how the choice of $a$ affects the middle block, use
\eqref{eq:xq} to write
\begin{equation}\label{eq:blocks}
 Q-aX=\sum_i x_i(x_i-a)-j x_p(a-x_p)+\sum_i y_i(y_i+a).
\end{equation}
At $a=x_p$ the middle block contributes zero. For $a>x_p$
its contribution is $-j x_p(a-x_p)$. In Section~\ref{sec:averaging}
we use this term to bound $j x_p^2$.

\section{The comparison family and the upper range}\label{sec:rows}

We first show that the family $w_\delta(i)$ in \eqref{eq:family}
attains the largest possible first entry for fixed $\delta$.
For $m\ge10$ we then compare $P(w_\delta(i))$ with $P(\lcen)$.
To prove that $\lcen$ is optimal for all $n\ge N_m$, we also need
a bound for arbitrary endpoint lifts. We prove this bound here
for $m\ge17$ and in Section~\ref{sec:range} for $10\le m\le16$.
From now on, we write $k=m-2$.

\subsection{The largest head entry}\label{sec:largest}
Take $a=x_p$ in Section~\ref{sec:centers}. Since
$c=(\lambda_p+\lambda_{d-q+1})/2=(1+x_p)\lambda_{d-q+1}$,
we have $w=z/(1+x_p)=\lambda/c$.
The middle entries are $1+\delta$ or $1-\delta$. For the head
and tail we have
\[
 w_r=1+\delta+2\,\frac{x_r-x_p}{1+x_p}\quad(1\le r\le p),\qquad
 w_{d-r+1}=1-\delta-2\,\frac{y_r}{1+x_p}\quad(1\le r\le q).
\]
For $w_\delta(i)$, the first entry is $1+\delta+2t$ and all
other entries are endpoints. Thus $y=0$, $x_1=x_p+(1+x_p)t$
and $x_2=\cdots=x_p$. Equation~\eqref{eq:blocks} now gives
$K(x_p)=t(t+\delta)$.

For each assignment in \eqref{eq:test}, put
\[
 b_{ii}=\frac{y_{ii}}{1+x_p},\qquad
 b_{ij}=\frac{x_{ij}-x_p+y_{ij}}{1+x_p}\quad(i<j).
\]
Subtracting $x_p((\sum_i u_i)^2-\|u\|_2^2)$ from both sides
of \eqref{eq:test} and dividing by $1+x_p$ gives
\begin{equation}\label{eq:pur-test}
 2\sum_{i\le j}b_{ij}u_iu_j\le\|u\|_2^2-\delta\Big(\sum_i u_i\Big)^2
 \qquad (u_i\ge0\text{ for all }i).
\end{equation}
Write $D=\sum_{i\le j}b_{ij}$. By \eqref{eq:scalar} at $k=m$,
$\|x\|_1+\|y\|_1\le m/2$, so
\[
 D=\frac{\|x\|_1+\|y\|_1-p x_p}{1+x_p}\le T:=\frac m2(1-m\delta).
\]
At $a=x_p$ the middle term in \eqref{eq:blocks} vanishes.
For $i<j$, expanding the product gives
\[
 (1+x_p)^2 b_{ij}(b_{ij}+\delta)
 =x_{ij}(x_{ij}-x_p)+y_{ij}(y_{ij}+x_p)
   +2(x_{ij}-x_p)y_{ij}.
\]
The last term is nonnegative. On the diagonal the corresponding
product is $y_{ii}(y_{ii}+x_p)$. Summing and using
$b_{ij}+\delta\le x_1+\|y\|_1$ gives
\begin{equation}\label{eq:paired-quadratic}
 K(x_p)\le\sum_{i\le j}b_{ij}(b_{ij}+\delta)\le(x_1+\|y\|_1)D .
\end{equation}

In terms of the parameter $t$ in \eqref{eq:family}, set
\begin{equation}\label{eq:pur-t}
 v=\frac{2\delta}{1-k\delta}=1-t,\qquad B=2+kv .
\end{equation}
We will use the identities
\[
 v=\delta B,\qquad T=\frac{mt}{B},\qquad
 J=\frac{T(1-T/m)}{m^2}=\frac{t(B-t)}{mB^2}.
\]

The coefficients $b_{ij}$ and the bound $D\le T$ refer to $a=x_p$.
When the center $1+a$ varies, we evaluate $t,v,B,T$ and $J$ at
$\delta=a/(1+a)$.

For $w_\delta(i)$ the only possibly nonzero coefficient in
\eqref{eq:pur-test} is $t$ at one off-diagonal position. By
symmetry we may take this position to be $(1,2)$.
Applying Cauchy--Schwarz to $(1,1,\sqrt v,\ldots,\sqrt v)$ and
$(\sqrt v u_1,\sqrt v u_2,u_3,\ldots,u_m)$ gives
\[
 v(\one^\top u)^2\le B\left[v(u_1^2+u_2^2)+\sum_{j=3}^m u_j^2\right],
\]
with equality for $u=(1,1,v,\ldots,v)$. Thus
\[
 \|u\|_2^2-\delta(\one^\top u)^2\ge t(u_1^2+u_2^2)\ge 2tu_1u_2.
\]
This proves \eqref{eq:pur-test} for $w_\delta(i)$, so its
normalization is an APPT spectrum.

Now return to an arbitrary endpoint lift. Place $x_1$ at $(1,2)$
and take $u=(1,1,v,\ldots,v)$. Both inequalities in the preceding
display are then equalities. To prepare for the first-row estimate
in Section~\ref{sec:first-row}, put $b=b_{11}+b_{12}$. Since
$u_1^2=u_1u_2=1$ and every other product $u_i u_j$ is at least
$v^2$, \eqref{eq:pur-test} gives
\begin{equation}\label{eq:largest-pair}
 b+v^2(D-b)\le t .
\end{equation}
It follows that $(x_1-x_p)/(1+x_p)\le b\le t$, so
$w_1\le1+\delta+2t$, with equality for $w_\delta(i)$.

\subsection{The upper endpoint of the exceptional interval}\label{sec:crossings}
For a member of the family \eqref{eq:family} to have purity at least
$P_{\mathrm{inn}}$, the second bound in \eqref{eq:free-slope} requires
$t(t+\delta)\ge nJ-\varepsilon/4$.
We first compare $t(t+\delta)$ with $nJ$ and treat $\varepsilon/4$
in Section~\ref{sec:parity}.

For $0\le\delta<1/m$ we have $J>0$, so $t(t+\delta)>nJ$ is
equivalent to $F(t)>n$, where
\begin{equation}\label{eq:ratio}
 F(t)=\frac{t(t+\delta)}{J}
 =\frac{mB(tB+v)}{B-t}=mtB+\frac{mB(v+t^2)}{B-t}.
\end{equation}
Here $v=1-t$, $B=m-kt$ and $\delta=v/B$ by
\eqref{eq:pur-t}. Thus $F$ depends only on $t$ for fixed $m$.
For $m\ge10$ the quadratic term $mtB$ is largest at $t_0=m/(2k)$.
At this point
\[
 F_0:=F(t_0)=\frac{m(m-2)(m+4)}{4(m-3)}
 =\frac{m(m+5)}4+\frac{7m}{4(m-3)} .
\]
The next lemma shows that $N_m-1=\lfloor F_0\rfloor$ is the largest
integer $n$ for which $F(t)>n$ for some $0<t\le1$.
The margin $2/m^2$ allows for the parity correction in
\eqref{eq:free-slope} and the rounding error in
Section~\ref{sec:examples}.

\begin{lemma}\label{lem:one-ratio}
For $m\ge10$ we have
\[
 F(t)<N_m-\frac2{m^2}\quad(0<t\le1),\qquad
 F(t_0+4/k^2)>N_m-1+\frac2{m^2}.
\]
\end{lemma}
\begin{proof}
Write $t=t_0+u/k^2$. Since $(B-t)/m=v+t/m$, subtracting
$F_0$ in \eqref{eq:ratio} gives
\[
 (v+t/m)k^2[F(t)-F_0]
 =u\left(\frac{5m-8}{2(m-3)}-u(v+1/k)\right).
\]
For $u<0$ this is negative. For $u\ge0$ we have
\[
 \frac{5m-8}{2(m-3)}\le3\le
 4-\frac8k+\frac{(k-8)u}{k^2}=8v+\frac uk
\]
since $k\ge8$. Substituting this bound gives
\[
 (v+t/m)k^2[F(t)-F_0]\le vu(8-u)\le16v .
\]
Thus $F(t)<F_0+16/k^2$ in either case.

For the lower bound take $u=4$, where $u(8-u)$ is largest.
Then $v+1/k=1/2-4/k^2$ and $(5m-8)/(2(m-3))>5/2$,
so $(v+t/m)k^2[F(t)-F_0]>2$. Since $v+t/m\le1$, we get
$F(t)>F_0+2/k^2>N_m-1+2/m^2$.

To bound $N_m-F_0$ from below, put $r=m-3\ge7$. Since
$4F_0=r^2+11r+31+21/r$, the integer $h=4N_m-(r^2+11r+31)$
satisfies $h>21/r$ and $h\equiv1-r(r-1)\pmod4$. Thus $h$ is
positive and odd. The value $h=1$ requires $r>21$ and
$r\equiv0,1\pmod4$, hence $r\ge24$. Similarly $h=3$ requires
$r>7$ and $r\equiv2,3\pmod4$, hence $r\ge10$. Considering
$h=1$, $h=3$ and $h\ge5$ in turn gives
\[
 4k^2(N_m-F_0)=(r+1)^2(h-21/r)>r(rh-21)
 \ge\min\{24\cdot3,10\cdot9,7\cdot14\}=72 .
\]
Thus $N_m-F_0>18/k^2>16/k^2+2/m^2$.
\end{proof}

\subsection{The parity correction in the upper range}\label{sec:parity}
For $m\ge10$ and $n\ge N_m$, Lemma~\ref{lem:one-ratio} gives
$F(t)<n-2/m^2$ for $0<t\le1$. To show that a counterexample would
satisfy $K(a)>F(t)J$, it suffices by \eqref{eq:free-slope} to prove
$\varepsilon/4<2J/m^2$. The difficulty is that $J$ tends to zero
as $\delta$ approaches $1/m$.

We prove the estimate throughout the upper range, including
$4\le m\le9$, and for all values of $a$ needed in
Section~\ref{sec:range}. The mean $a_*$ of $x_2,\ldots,x_p$ satisfies
\[
 x_p\le a_*:=\frac{\|x\|_1-x_1}{p-1}
 \le\frac{\|x\|_1}{p}\le\frac1{m-1}
\]
by the ordering of $x$ and \eqref{eq:scalar}.

\begin{lemma}\label{lem:rounding-near}
In the upper range every counterexample satisfies
\[
 K(a)>(n-2/m^2)J>0\qquad(0\le a\le\max\{a_*,1/m\}).
\]
\end{lemma}
\begin{proof}
We first bound $x_1+\|y\|_1$ from below at $a=x_p$.
We then use this bound to estimate $J$ throughout the stated
range of $a$.
Put $w=z/(1+x_p)$ and $S=\one^\top w-(d-g)$.
Since $\mathcal G(w)\ge0$ and $g=n/m-\varepsilon$,
\eqref{eq:lift-error} with $c=1$ gives
\[
 4K(x_p)\ge4nJ-\varepsilon+\frac{S^2}{d-g}.
\]
Compare $w$ with $\widehat w=w_{1/m}(p+j)$. By \eqref{eq:two-values},
$P(\widehat w)\le P(\lcen)$, with equality only if $\widehat w$
normalizes to $\lcen$. Thus $w\ne\widehat w$. In particular
$T>0$, since $T=0$ would give $D=0$ and $\delta=1/m$.

Put $\widehat S=\one^\top\widehat w-(d-g)$. Since
$\|\widehat w-\one\|_2^2=d/m^2=n/m$, the same identity gives
\[
 0\ge4\mathcal G(\widehat w)=\varepsilon-\frac{\widehat S^2}{d-g}.
\]
Hence $h:=\sqrt{(d-g)\varepsilon}\le|\widehat S|$, and the
formula for $\varepsilon$ in Section~\ref{sec:ranges} gives $h\le1/m$.

Replace the head and tail entries of $w$ by $1+\delta$ and
$1-\delta$, respectively. By Section~\ref{sec:largest}, the sum
of the absolute changes is $2D$. Replacing $\delta$ by $1/m$
then gives $\widehat w$. Thus
\[
 |S-\widehat S|\le2D+d(1/m-\delta)\le2T(1+n/m).
\]
Since $h-|S|\le|S-\widehat S|$ and $d-g\ge n(m-1/m)>2(m+n)$
in the upper range, we get
\[
 \varepsilon-\frac{S^2}{d-g}
 \le\frac{2h(h-|S|)}{d-g}
 \le\frac{2h|S-\widehat S|}{d-g}\le\frac{2T}{m^2}.
\]
Using $m^2J=T(1-T/m)\ge T/2$ and \eqref{eq:paired-quadratic}, we get
\[
 x_1+\|y\|_1\ge\frac{K(x_p)}T\ge\frac{n-1}{2m^2}
 \ge\frac{1+m/20}{m-1}.
\]
The last inequality is equivalent to
$n\ge m(m+21)/10+1+21m/[10(m-1)]$, so it suffices to show
$n\ge m(m+21)/10+4$. For $4\le m\le9$ we have
\[
 n\ge7m/2=m(m+21)/10+4+(m-4)(10-m)/10.
\]
For $m\ge10$ we have $n>m(m+5)/4>m(m+21)/10+4$.
In both cases $n\ge7m/2$, so
$m^4\varepsilon\le2m^2/[7(m^2-1)]<1/3$.

Now let $0\le a\le a_*$ and evaluate $T=m(1-m\delta)/2$ at
$\delta=a/(1+a)$. Since $(p-1)a\le\|x\|_1-x_1$, we have
\[
 x_1+\|y\|_1\le m/2-(p-1)a=a+(1+a)T\le\frac{1+mT}{m-1}.
\]
Thus $T\ge1/20$, also true for $a\le1/m$ since then $T\ge m/[2(m+1)]$.
Since $T(1-T/m)$ is increasing on $[1/20,m/2]$, we have
\[
 8m^2J=8T(1-T/m)\ge\tfrac25(1-1/(20m))>1/3>m^4\varepsilon .
\]
Thus $\varepsilon/4<2J/m^2$, and \eqref{eq:free-slope} gives the claim.
\end{proof}

\subsection{The first row and optimality in the upper range}\label{sec:first-row}
Take $a=x_p$. For a counterexample in the upper range,
Lemma~\ref{lem:rounding-near} gives $J>0$ and hence $t>0$ by
Section~\ref{sec:largest}. If $m\ge10$, we can therefore use
Lemma~\ref{lem:one-ratio} to obtain $K(x_p)>F(t)J=t(t+\delta)$.
For $m\ge17$ we derive a contradiction by estimating the first
row of $(b_{ij})$. In Section~\ref{sec:diagonal} we use the same
row estimate to bound $y_1$ for $4\le m\le16$.

In \eqref{eq:test}, assign the entries of $x$
above the diagonal in nonincreasing order, row by row from left
to right. Independently assign the entries of $y$ on and above the
diagonal in the same order.
For the coefficients of Section~\ref{sec:largest} we then have
$b_{11}=(1-\delta)y_1$ and
$b_{12}\ge\cdots\ge b_{1m}\ge b_{ij}$ for $2\le i\le j$.

Write $R=\sum_j b_{1j}$. For $\theta\ge\delta+1/8$ and
$0\le \sigma\le R-b_{11}$, we claim that
\begin{equation}\label{eq:row-bound}
 K(x_p)+b_{11}(2-\delta-b_{11})\le
 1+(m-1)\theta^2+\delta \sigma-\delta(1+(m-1)\theta+\sigma)^2.
\end{equation}
The right side is nonincreasing in $\sigma$, so it suffices to take
$\sigma=R-b_{11}$.
Take $u_1=1$ and $u_j=b_{1j}+\theta$ for $j>1$. For $2\le i\le j$,
both $u_i$ and $u_j$ are at least $b_{ij}+\theta$. Thus
$2u_i u_j\ge b_{ij}+\delta$ since $2(r+1/8)^2-r=2(r-1/8)^2$
for $r=b_{ij}+\delta$. For the first row,
$2b_{1j}u_j-u_j^2=b_{1j}^2-\theta^2$ for $j>1$.
Substitute in \eqref{eq:pur-test}, add $\delta(R-b_{11})$ and
use \eqref{eq:paired-quadratic} to obtain \eqref{eq:row-bound}.

\begin{lemma}\label{lem:row}
If $K(x_p)>t(t+\delta)$, then $y_1<1/8$ for $4\le m\le16$
and $K(x_p)\le m(m+5)J/4$ for $m\ge17$.
\end{lemma}
\begin{proof}
Put $\Delta=K(x_p)-t(t+\delta)>0$. Then $D>t>0$ since
$K(x_p)\le D(D+\delta)$ by \eqref{eq:paired-quadratic} and $D\le mt/B$.
We first show that $R>t$, which will allow us to take
$\sigma=t-b_{11}$ in \eqref{eq:row-bound}.
Suppose instead that $R\le t$. Put $c=b_{1m}$ and $M=(t-v^2D)/(1-v^2)$.
The $p$ entries with $2\le i\le j$ have sum $D-R\ge D-t$
and each is at most $c$, so $pc\ge D-t$. Replace $b_{11}$ and
$b_{12}$ by their sum $b$. This can only increase the sum of
squares. By \eqref{eq:largest-pair}, the resulting $m-1$ entries
in the first row belong to $[c,M]$.
Applying $r^2\le M(r-c)+cr$ to these entries and $r^2\le cr$
to the remaining entries gives
\[
 K(x_p)\le Mt-c[(m-1)M-D]+\delta D.
\]
The expression $(m-1)M-D$ decreases with $D$. Evaluating it at
$D=mt/B$ gives the lower bound $kt(1+mv)/[B(1+v)]$, which is at
least $p\delta t/(1+v)$ since $km\ge p$ and $\delta=v/B$.
Using $pc\ge D-t$ now gives
\[
 \Delta\le\left(\delta-\frac{v^2+\delta t}{1+v}\right)(D-t)
 =\frac{v(2\delta-v)}{1+v}(D-t)\le0,
\]
a contradiction. Thus $R>t$.

Since $b_{11}\le t<R$, we may take $\sigma=t-b_{11}$ in
\eqref{eq:row-bound}. Choose $\theta$ as close to $v$ as the
constraint $\theta\ge\delta+1/8$ allows. Thus $\theta=v+h$, where
$h=(\delta+1/8-v)_+\le t/8$ since $\delta\le v/2$.
Expanding about $\theta=v$ and using $1+(m-1)v+t=B$ and
$\delta B=v$, we obtain
\[
 \Delta+b_{11}(2t-b_{11})\le(m-1)h^2-\delta((m-1)h-b_{11})^2.
\]
In particular $h>0$ since $b_{11}\le t$. For $m\le16$, the right
side is at most $15t^2/64$. Thus $(t-b_{11})^2>49t^2/64$ and
$y_1=b_{11}/(1-\delta)\le b_{11}/t<1/8$.

Now let $m\ge17$. Expanding the square and using
$2(m-1)\delta h\le2h\le 2t-b_{11}$ gives
\[
 \Delta\le(m-1)(1-(m-1)\delta)h^2\le\frac{(k+1)t}{32B}
\]
since $1-(m-1)\delta=(2-v)/B$. If $v\ge1/6$, then
$B\ge9/2$ and $v-\delta=v(1-1/B)\ge7/54>1/8$,
contradicting $h>0$. Thus $v<1/6$.

To prove $K(x_p)\le m(m+5)J/4$, use $K(x_p)=t(t+\delta)+\Delta$ and
$J=t(B-t)/(mB^2)$. Substituting our upper bound on $\Delta$
and multiplying by $B^2/t$ reduces the claim to
\[
 tB^2+vB+\frac{k+1}{32}B\le\frac{k+7}4(B-t).
\]
The right side minus the left side is concave on $[0,1/6]$,
with second derivative $k(6+6kv-2k)<0$. Its endpoint values
$(3k-37)/16$ and $(k+9)(23k-324)/1728$ are positive.
\end{proof}

\begin{samepage}
\begin{proposition}\label{prop:upper}
For $m\ge17$ and $n\ge N_m$, the unique maximizing ordered APPT
spectrum is $\lcen$.
\end{proposition}
\begin{proof}
Since $x_p\le a_*$, Lemmas~\ref{lem:one-ratio}
and~\ref{lem:rounding-near} would give, for any counterexample,
\[
 K(x_p)>(n-2/m^2)J>F(t)J=t(t+\delta).
\]
Lemma~\ref{lem:row} and the formula for $F_0$ now give the contradiction
\[
 n-2/m^2<K(x_p)/J\le m(m+5)/4<N_m-2/m^2.\qedhere
\]
\end{proof}
\end{samepage}

\section{The upper bound in the remaining dimensions}\label{sec:range}

By Proposition~\ref{prop:upper}, two cases remain outside the
exceptional interval. We must prove optimality of $\lone$ in the
lower range for $4\le m\le41$ and of $\lcen$ in the upper range
for $4\le m\le16$, with uniqueness in both cases.

First we show that any counterexample would give one with a
constant tail (Lemma~\ref{lem:transfer}). For a constant tail,
$Q=\|x\|_2^2+j x_p^2$. We bound $j x_p^2$ in terms of the head
alone (Proposition~\ref{prop:middle}) and then apply the estimates
for the head in Proposition~\ref{prop:heads}.

Both steps use $K(a)>t(t+\delta)$ from Lemma~\ref{lem:slope}.
We treat $X\le1$ separately in the first step. In the second,
$X>1$ by Section~\ref{sec:blocks}.

\subsection{A common reference value for the lower range}
Recall that $\delta=a/(1+a)$, $t$ is given by \eqref{eq:family} and
$U_d(\delta)=1-9/(d+8)-d\delta^2/4$.
For fixed $m$ we compare all dimensions in the lower range with
one value $D_m$, allowing $d$ in $U_d$ and $\Theta_d$ to be
any positive real number. The $\delta^2$ terms in $U_d(\delta)$
and $nJ$ cancel, giving
\[
 U_d(\delta)-\frac dm J=-\frac{f(d)}4,\qquad
 f(d)=\frac d{m^2}-4+\frac{36}{d+8}.
\]
For $4\le m\le9$ let $D_m$ be the unique zero of $f$ in
$(4m^2-10,4m^2-9)$, which exists by Section~\ref{sec:ranges}.
Then $U_{D_m}(\delta)=(D_m/m)J$ for every $\delta$.
For $10\le m\le41$ take $D_m=m(n_0(m)-1)$, the largest dimension
in the lower range. In both cases $d\le D_m$ throughout that range.

Set $s_m=\Theta'_{D_m}(1)=6/(D_m+2)<1/m$.
For $a\le s_m$ we use the tangent to $\Theta_{D_m}$ at $1$.
For $a>s_m$ we compare with the family \eqref{eq:family}.

\begin{lemma}\label{lem:reference}
For $4\le m\le41$ we have $D_m+8\le51(m-2)$. Moreover, if
$s_m<a<1/(m-1)$ and $\delta=a/(1+a)$, then
\[
 U_{D_m}(\delta)>t(t+\delta).
\]
\end{lemma}
\begin{proof}
Put $c=(D_m+8)/k$ and $r=k(1-t)$, where $k=m-2$.
Then $6/(D_m+8)<\delta=r/[k(r+2)]<1/m$, so
$r_0:=12/(c-6)<r<k$. Substitution gives
\[
 \frac{c[U_{D_m}(\delta)-t(t+\delta)]}{k\delta^2r(r+3)}
 =R_c(r)-\frac ck,\qquad
 R_c(r)=\frac{c(4+2r)-(c-6-12/r)^2/4}{r(r+3)} .
\]
At $r_0$ we have $R_c(r_0)>c/k$ since $4+2r_0>r_0(r_0+3)/k$.
At $r=k$ we have $R_c(k)\ge c/k$ since $t=0$ and
$4U_{D_m}(1/m)=-f(D_m)\ge0$. Differentiating gives
\[
 R_c'(r)=\frac{(c-22-4r-36/r)[cr(2r+3)-18(r+2)]}{4r^3(r+3)^2}.
\]
The second factor in the numerator is positive since $cr>6(r+2)$.
Thus at any interior critical point, $c=22+4r+36/r\ge46$.
Substituting this value of $c$ gives
\[
 81R_c(r)+8(c-43)^2
 =684+16(r-3)^2(2-3/r)^3 .
\]
For $0<r\le3/2$ we have $22+4r+36/r\ge52$. Thus $c<51$
implies $r>3/2$ at a critical point, so the last term is
nonnegative. It therefore suffices to verify
\[
 c<51,\qquad 81c/k+8(c-43)^2<684\quad\text{if }c\ge46.
\]
For $k\le6$ we have $c<(4m^2-1)/k<46$. For $k=7$, use
$c<323/7$ in both inequalities. For $k\ge26$ we have $n_0(m)\le48$, so
$c\le47+102/k<51$ and $81\cdot51/26+8\cdot8^2<684$.
For $8\le k\le25$, both $c$ and $c/k$ decrease on each interval
where $n_0(m)$ is constant, since
$c=n_0(m)-1+(2n_0(m)+6)/k$. Thus it suffices to check the left
endpoints $k=8,9,10,11,13,14,16,18,21$. Substitution gives
$c<51$ and
\[
 684k^2-81(D_m+8)-8(D_m+8-43k)^2\ge7.
\]
The minimum is $7$ at $k=9$. Thus $R_c(r)>c/k$ at every interior
critical point.
\end{proof}

\subsection{A lower bound for a counterexample}
Recall that $a_*$ is the mean of $x_2,\ldots,x_p$. In
Section~\ref{sec:diagonal} we apply the next lemma with $a=x_p$
for $m\le16$ and $X>1$. In Section~\ref{sec:averaging} we take
$a$ to be the mean of the last
$\binom{m-3}{2}$ entries of $x$ if $m\ge5$, and $a=x_p$ if $m=4$.

\begin{lemma}\label{lem:slope}
In the ranges of this section, any counterexample with $X>1$
satisfies $K(a)>t(t+\delta)$ for $x_p\le a\le a_*$.
If $m\le16$, it also satisfies $Q>1+(X-1)/115$.
\end{lemma}
\begin{proof}
We first explain why the tangent bound $Q>1+s_m(X-1)$ suffices
for $a\le s_m$. It implies the second assertion since $D_m\le688$
and hence $s_m\ge1/115$ for $m\le16$. It also gives
\[
 Q-aX=(Q-s_m X)+(s_m-a)X>1-s_m+(s_m-a)=1-a
\]
since $X>1$. Thus $t=1-v\le1-2\delta$ gives
\[
 K(a)>\frac{1-a}{(1+a)^2}=(1-2\delta)(1-\delta)\ge t(t+\delta).
\]
In the lower range, \eqref{eq:one} and $d\le D_m$ give
$Q\ge\Theta_d(X)\ge\Theta_{D_m}(X)$. Since $X>1$, the last
quantity strictly exceeds the tangent line $1+s_m(X-1)$.
Completing the square gives
\[
 Q-aX\ge\min_{r\in\mathbb R}(\Theta_{D_m}(r)-ar)=(1+a)^2U_{D_m}(\delta).
\]
Thus Lemma~\ref{lem:reference} applies for $s_m<a<1/(m-1)$.
At $\delta=1/m$ we use $d$ itself in \eqref{eq:free-slope}, since
$f(d)<0$ in the lower range. This gives
$K(a)\ge U_d(1/m)=-f(d)/4>0=t(t+\delta)$.

In the upper range, Lemma~\ref{lem:rounding-near} applies for
$0\le a\le a_*$ and also at $a=s_m$ since $s_m<1/m$.
For $4\le m\le9$ we claim that $K(a)>(D_m/m)J=U_{D_m}(\delta)$.
If $\varepsilon=0$, then \eqref{eq:free-slope} gives
$K(a)\ge nJ>(D_m/m)J$ since $d>D_m$ and $J>0$.
Otherwise $d$ is even, so $d\ge4m^2-8>D_m+1$ and
$n-2/m^2>D_m/m$. The claim then follows from
Lemma~\ref{lem:rounding-near}. Thus Lemma~\ref{lem:reference}
applies for $a>s_m$. At $a=s_m$ we obtain
$Q-s_m X>1-s_m$ since $\Theta_{D_m}(r)-s_m r$ is minimized at $r=1$.

For $10\le m\le16$, Lemmas~\ref{lem:one-ratio}
and~\ref{lem:rounding-near} give $K(a)/J>n-2/m^2>F(t)$.
Since $n\ge4m+1$, taking $a=s_m$ also gives
\[
 Q-s_m X>(1+s_m)^2 4mJ=1-s_m+s_m[3-(m^2-1)s_m]>1-s_m
\]
since $D_m=m(n_0(m)-1)\ge2m^2$ for $10\le m\le16$.
\end{proof}

\subsection{Choosing the diagonal entries}\label{sec:diagonal}
Recall that the largest entries of $y$ correspond to the smallest
tail entries of $z$. To obtain a constant tail, we place $m$
consecutive entries of $y$ on the diagonal in \eqref{eq:test} and
pair the others with the entries of $x$. For $m\le16$ we can
start with $y_1$. For larger $m$ we skip the first $r$ entries
of $y$ to keep the diagonal entries small. We then pair these
$r$ entries with $x_1,\ldots,x_r$ and need a lower bound on the
mean of $x_1,\ldots,x_r$.

\begin{lemma}\label{lem:diagonal}
For a counterexample in the ranges of this section, take $r=0$ if
$m\le16$ and $r=\lfloor p/6\rfloor$ if $17\le m\le41$.
In both cases $y_{r+1}<B_m:=3/(m+1+16/m)$. If $r>0$, then also
\begin{equation}\label{eq:chosen}
 \bar x:=\frac1r\sum_{i\le r}x_i>\frac{\|x\|_1}{p}+4P_{\mathrm{inn}} .
\end{equation}
\end{lemma}

\subsubsection{Proof for $4\le m\le16$}
Take $r=0$ and $a=x_p$. Since $(m-4)(16-m)\ge0$,
$B_m\ge4/(m+8)\ge1/6$. For $X>1$, Lemmas~\ref{lem:slope}
and~\ref{lem:row} give $y_1<1/8<B_m$.

Suppose $X\le1$. To bound $K(x_p)$ from below, put $u=(X-1)/(d+2)\le0$.
By \eqref{eq:one},
\[
 Q-x_p X\ge 1-x_p+[6-(d+2)x_p]u+(d+8)u^2.
\]
The coefficient of $d$ on the right is $u(u-x_p)\ge0$.
Replacing $d$ by $m^2$, minimizing over $u\in\mathbb R$ and
dividing by $(1+x_p)^2$ gives $K(x_p)\ge U_{m^2}(\delta)$.
Also $b_{11}=(1-\delta)y_1$ and $0\le y_1\le1/2$, so
\[
 b_{11}(2-\delta-b_{11})-y_1(2-y_1)+\delta
 =\delta(1-y_1)(1-2y_1+\delta y_1)\ge0.
\]
Taking $\theta=\delta+1/8$ and $\sigma=0$ in \eqref{eq:row-bound} gives
\[
 \begin{aligned}
 y_1(2-y_1)&\le 1+(m-1)\theta^2-\delta(1+(m-1)\theta)^2+\delta-U_{m^2}(\delta)\\
 &=\frac{m-1}{64}+\frac9{m^2+8}+\frac{k^2\delta^2}4
    -(m-1)^2\delta\theta^2\\
 &\le\frac{m-1}{64}+\frac{18}{m(m+8)}
 <\frac4{m+8}\left(2-\frac4{m+8}\right).
 \end{aligned}
\]
Here we used $2\theta^2\ge\delta$ and $2(m^2+8)\ge m(m+8)$.
For the strict inequality, multiply by $m+8$. The left side minus
the right side is convex in $m$ and negative at $m=4$ and $m=16$.
Since $y_1\le1/2$, we obtain $y_1<4/(m+8)\le B_m$.

\subsubsection{Proof for $17\le m\le41$}
For these $m$ only the lower range remains, so $n<n_0(m)$
and $P_{\mathrm{inn}}=P(\lone)$.
Since $y$ is nonincreasing, \eqref{eq:tail-partial} with
$s=r+1$ and $r=\lfloor p/6\rfloor$ gives
\[
 y_{r+1}\le\frac1{\sqrt{2(r+1)}}<\sqrt{3/p}<\frac3{m+2}<B_m
 \qquad(m\ge17).
\]

To prove \eqref{eq:chosen}, take $a=\|x\|_1/p$, the mean of all
entries of $x$. This mean can exceed $a_*$, so we use
\eqref{eq:free-slope} directly. Suppose $\bar x\le a+4P_{\mathrm{inn}}$.
To bound both sums in \eqref{eq:blocks}, use \eqref{eq:weighted} with
\[
 u_1=u_2=\sqrt{21/40},\qquad u_3=\cdots=u_m=\sqrt{3/(4k)} .
\]
Then $\|u\|_2^2/2=9/10$ and $u_1u_3\ge1/10$ since $k\le39$.

The sum of the $s$ largest products $u_i u_j$ with $i\le j$ is
at least $\sum_{i\le s}y_i$. Indeed, the first three products
are $21/40>y_1$, the next $2k$ are at least $1/10$, and the rest
equal $3/(4k)$. For $s\ge3$ their partial sums are therefore at least
\[
 \begin{cases}
  5/4+s/10 & (3\le s\le 2k+3),\\
  k/6+3s/(4k) & (s\ge 2k+3),
 \end{cases}
\]
where the second bound uses $3/40+k/5-9/(4k)\ge k/6$.
Both bounds are at least $\sqrt{s/2}$ by the arithmetic--geometric
mean inequality. The comparison now follows from \eqref{eq:tail-partial}.

For the head, let $W_s$ be the sum of the $s$ largest products
$u_i u_j$ with $i<j$. We claim that
\[
 W_s-\frac{s}{m-1}\ge\max\{2/5,2s/p\}
 \ge\sum_{i\le s}(x_i-a)\qquad(1\le s\le p).
\]
The successive differences of $W_s$ are nonincreasing. Thus
$W_s-s/(m-1)$ is concave in $s$, whereas $\max\{2/5,2s/p\}$ is
convex. For the first inequality it suffices to check $s=1$ and
$s=p$. We have $W_1=21/40$ and
\[
 W_p=\frac{3k}{8}+\frac3{20}+\sqrt{\frac{63k}{40}}\ge m/2+2,
\]
since the difference is concave in $k$ and positive at $15$ and $39$.
For the second inequality, $2p<m^2-4<1/P_{\mathrm{inn}}$ gives
$\bar x-a<2/p$. If $s\ge r$, the first $s$ entries have mean at
most $\bar x$. If $s\le r$, the last $p-s$ entries have mean at
least that of the last $p-r$, so
\[
 \sum_{i\le s}(x_i-a)=\sum_{i>s}(a-x_i)
 \le\frac{p-s}{p-r}r(\bar x-a)<2/5
\]
since $r\le p/6$.

Thus every partial sum of the ordered head products is at least
the corresponding partial sum of $(x_i-a+1/(m-1))_{i=1}^p$.
The same comparison holds for the ordered tail products and $y$.
Since $x$ and $y$ are nonnegative and nonincreasing, summation by
parts preserves these inequalities when we weight the head products
by $x$ and the tail products by $y$. Using \eqref{eq:weighted}
and $\|x\|_1/(m-1)=ma/2$, we obtain
\[
 \sum_i x_i(x_i-a)+\frac{ma}2+\|y\|_2^2\le\frac9{10}.
\]
Using $\|y\|_1\le m/2-pa$ in \eqref{eq:blocks} gives $Q-aX\le9/10-pa^2$.
With $\delta=a/(1+a)$, \eqref{eq:free-slope} now gives
\[
 1-\frac9{d+8}\le\frac9{10}(1-\delta)^2+(d/4-p)\delta^2
 \le\frac9{10}+\left(\frac{11}4-\frac95+\frac9{10m}\right)\frac1m
 <\frac{31}{32},
\]
a contradiction since $d\ge17^2$. For the second inequality, replace
$d/4-p$ by $11m/4$ and use convexity in $\delta$ on $[0,1/m]$.
The estimate $d/4-p\le11m/4$ follows from $n\le2m+9$, since
$(262m-729)/(5m)-2m$ decreases for $m\ge17$ and is less than $10$
at $17$. This proves \eqref{eq:chosen}.\qed

\subsection{Reduction to a constant tail}
\begin{lemma}\label{lem:transfer}
In the lower range for $4\le m\le41$ and the upper range for
$4\le m\le16$, any counterexample with a nonconstant tail gives
one with a constant tail and purity strictly greater than $P_{\mathrm{inn}}$.
\end{lemma}
\begin{proof}
Let $z$ be the lift of a counterexample with nonconstant tail,
scaled as in Section~\ref{sec:scaled}. We will construct a lift $z'$
with constant tail and $\mathcal G(z')>\mathcal G(z)$.

Choose $r$ as in Lemma~\ref{lem:diagonal} and place
$y_{r+1},\ldots,y_{r+m}$ on the diagonal.
Put $I=\{r+1,\ldots,r+m\}$ and let $\beta$ be the mean of the
entries of $y$ indexed by $I$. Since $r+m<q$, the remaining
entries include $y_q=0$. List them as
$\widehat y_1\ge\cdots\ge\widehat y_p=0$. Set $\tau=1-2\beta$.
Then $\tau>0$ since $\beta\le y_{r+1}<B_m<1/2$.
Pair $x_i$ with $\widehat y_i$ above the diagonal and average
\eqref{eq:test} over all permutations of the diagonal. Its contribution
is $2\beta\|u\|_2^2$ on average. Subtracting this term and dividing
by $\tau$ shows that \eqref{eq:test} holds for every assignment
with $x_i$ replaced by $(x_i+\widehat y_i)/\tau$ and $y$ replaced
by zero.

For the new middle block, choose $j'=\min\{j,\ell-j\}$ upper
endpoints. Thus $j'\le j$ and $j+j'\le\ell$, with $j+j'=\ell$
if $j'<j$. We will use these relations to compare the values
of $\mathcal G$. Put
\[
 z'=\big((\tau+2(x_i+\widehat y_i))_{i=1}^{p},\,
          (\tau+2x_p)^{[j']},\,\tau^{[\ell-j'+q]}\big).
\]
Since $\widehat y_p=0$, the smallest head entry of $z'$ is
$\tau+2x_p$. Thus the middle entries are endpoints.
The head parameters of $z'/\tau$ are $(x_i+\widehat y_i)/\tau$
and its tail consists of ones. Thus the averaged inequality shows
that $z'$ is APPT after normalization.

To compare $\mathcal G(z')$ and $\mathcal G(z)$, put
$L=2\|x\|_1+(j+j')x_p$ and define $c$ by
\[
 (d-g)c=\frac{\one^\top z+\one^\top z'}2=d(1-\beta)+L-m\beta.
\]
Since $1/(d-g)=P_{\mathrm{inn}}$, factoring the difference of
squares in the definition of $\mathcal G$ gives
\[
 4\big(\mathcal G(z')-\mathcal G(z)\big)
 =\langle z'-z,z'+z-2c\one\rangle .
\]
Since $\tau=1-2\beta$, we first separate the common change
$-2\beta\one$ in $z'-z$. It contributes $4\beta gc$ to the
inner product because $\one^\top(z'+z-2c\one)=-2gc$.
The remaining vector $z'-z+2\beta\one$ has entries $2\widehat y_i$
in the head and $2y_i$ in reverse order in the tail. In the
middle it has $j-j'$ entries equal to $-2x_p$ and all others zero.

Put $\nu=c-(1-\beta)$ and $b=gc/m-\nu$. Summing over the three
blocks and dividing by four gives
\[
 \begin{aligned}
 \mathcal G(z')-\mathcal G(z)
 &=\beta gc+\sum_i\widehat y_i(2x_i+\widehat y_i-\nu)
    -\sum_i y_i(y_i+\nu)+(j-j')x_p(\nu-x_p)\\
 &=2\sum_i\widehat y_i(x_i-\nu)+\sum_{i\in I}y_i(b-y_i)
   +(j-j')x_p(\nu-x_p).
 \end{aligned}
\]
In the last step the squares $\widehat y_i^2$ cancel, and
$\sum_{i\in I}y_i=m\beta$.

The definitions of $c$ and $b$ give
\[
 (d-g)\nu=L+g(1-\beta)-m\beta,\qquad (d-m)\nu=L+m(b-\beta).
\]
Since $j+j'\le\ell$, $p x_p\le\|x\|_1$ and $2p+\ell=d-m$,
we have $L\le(d-m)\|x\|_1/p$.
For $r>0$ we are in the lower range, so $g<4\le m$ and
$\nu\le \|x\|_1/p+4P_{\mathrm{inn}}<\bar x$ by \eqref{eq:chosen}.

We claim that $b>B_m$. Otherwise $\|x\|_1+m\beta\le m/2$ gives
\[
 \nu\le \|x\|_1/p+\frac{B_m-\beta}{n-1}\le\frac{1+B_m-3\beta}{m-1}.
\]
Since $c=1-\beta+\nu>0$ and $g_0=4-36/(m^2+8)\le\min\{g,m\}$,
\[
 mB_m\ge gc-m\nu\ge g_0c-m\nu\ge
 g_0(1-\beta)-(m-g_0)\frac{1+B_m-3\beta}{m-1}.
\]
The last expression decreases in $\beta$ since $(m+2)g_0>3m$.
At $\beta=B_m$ it exceeds $mB_m$ by
$36m(2m-5)/[(m-1)(m^2+8)(m^2+m+16)]$, a contradiction.

Let $\bar y$ be the mean of $\widehat y_{r+1},\ldots,\widehat y_p$.
We claim that
\[
 \sum_i\widehat y_i(x_i-\nu)\ge \bar y(\|x\|_1-p\nu),\qquad
 \sum_{i\in I}y_i(b-y_i)\ge m\bar y(b-\beta).
\]
For the first inequality, apply Chebyshev's sum inequality to the
last $p-r$ indices. If $r>0$, apply it also to the first $r$ indices,
where the mean of $\widehat y_i$ is at least $\bar y$ and the mean of
$x_i-\nu$ is $\bar x-\nu>0$.

The second inequality follows from $\bar y\le y_i<b$ on $I$.
If $\beta>0$, then $\bar y<\beta$ since $\widehat y_p=0$, so the
second inequality is strict. If $\beta=0$, then $\bar y=0$ and all
positive entries of $y$ occur among the first $r$. In this case
the first inequality is strict because $\bar x>\nu$ and $y_1>0$.

Thus the first two terms in the final expression for
$\mathcal G(z')-\mathcal G(z)$ have sum strictly greater than
\[
 \bar y[2(\|x\|_1-p\nu)+m(b-\beta)]=\bar y[\ell\nu-(j+j')x_p]\ge0.
\]
Indeed, $(2p+\ell)\nu=L+m(b-\beta)$ gives the equality.
Since $b>\beta$ and $\|x\|_1\ge p x_p$, the same identity gives
\[
 \ell\nu\ge\frac{\ell(2p+j+j')}{2p+\ell}\,x_p\ge(j+j')x_p,
\]
where the last step uses $j+j'\le\ell$. If $j'<j$, then
$j+j'=\ell>0$, so $\nu\ge x_p$. Thus the remaining term
$(j-j')x_p(\nu-x_p)$ is always nonnegative, and
$\mathcal G(z')>\mathcal G(z)\ge0$.
\end{proof}

\subsection{Bounding the contribution of the middle entries}\label{sec:averaging}
By Lemma~\ref{lem:transfer} we may now assume that the tail is
constant. Then $y=0$, so \eqref{eq:xq} becomes
\[
 X=\|x\|_1+j x_p,\qquad Q=\|x\|_2^2+j x_p^2 .
\]
By Section~\ref{sec:blocks}, any such counterexample has $X>1$.

For $h\in\{2,3\}$, let $I_h$ consist of the last $\binom{m-h}{2}$
indices of $x$. To see which entries these indices represent,
fill the positions above the diagonal in \eqref{eq:test} with
$x_1,\ldots,x_p$ in order, row by row. The indices in $I_h$
then correspond to the lower right $(m-h)\times(m-h)$ block.
The first two rows contain $2m-3$ positions above the diagonal,
and the third adds $m-3$. Thus
\[
 I_2=\{i:2m-3<i\le p\},\qquad I_3=\{i:3m-6<i\le p\}.
\]
Let $c_h=\max_{i\in I_h}x_i$ if $I_h$ is nonempty and $c_h=0$
otherwise. Replacing $x_i^2$ by $c_h x_i$ for $i\in I_h$
changes the sum of squares by the nonnegative amount
\[
 H_h=\sum_{i\in I_h}x_i(c_h-x_i).
\]
We use $h=3$ here and both choices of $h$ in Appendix~\ref{sec:heads}.
Our goal is to show that $H_3$ is at least the contribution
$j x_p^2$ of the middle block to $Q$. Let $a$ be the mean of the
entries indexed by $I_3$. For $m=4$, the set $I_3$ is empty and
we take $a=x_p$.

For $i\in I_3$, replace $x_i$ by $a$. The next lemma bounds the
contribution of the unchanged entries $x_1,\ldots,x_{3m-6}$ at
the center $1+a$. As before, $\delta=a/(1+a)$ and $t$ is given
by \eqref{eq:family}.

\begin{lemma}\label{lem:sparse}
Suppose \eqref{eq:test} holds with $y=0$ for every assignment and
$x_i=a$ for $i\in I_3$, where $a$ is the smallest entry of $x$.
Then
\[
 \frac{1}{(1+a)^2}\sum_{i\notin I_3}x_i(x_i-a)\le t(t+\delta).
\]
\end{lemma}

We prove Lemma~\ref{lem:sparse} in Section~\ref{sec:averaged-estimate}.
We first show how it bounds the contribution of the middle entries.

\begin{proposition}\label{prop:middle}
Every counterexample with a constant tail in the ranges of this
section satisfies $j x_p^2\le H_3$.
\end{proposition}
\begin{proof}
Let $x$ denote the vector of head parameters before averaging.
Since its entries are nonincreasing, $x_p\le a\le a_*$, where
$a_*$ is the mean of $x_2,\ldots,x_p$.

Averaging \eqref{eq:test} over permutations within $I_3$ replaces
each entry of that block by $a$ and preserves the test for every
assignment. The averaged vector has minimum $a$, while the $j$
upper endpoints in the original lift are still $1+2x_p$.
Apply Lemma~\ref{lem:sparse} to the averaged head and
Lemma~\ref{lem:slope} to the original lift at the same center
$1+a$. This gives
\[
 \frac{\sum_{i\notin I_3}x_i(x_i-a)}{(1+a)^2}
 \le t(t+\delta)< K(a)=\frac{Q-aX}{(1+a)^2}.
\]
Subtract the contribution of the first $3m-6$ entries in
\eqref{eq:blocks}. Since $\sum_{i\in I_3}(a-x_i)=0$, we obtain
\[
 j x_p(a-x_p)<\sum_{i\in I_3}x_i(x_i-a)
 =\sum_{i\in I_3}(c_3-x_i)(a-x_i)
 \le(a-x_p)\sum_{i\in I_3}(c_3-x_i).
\]
The strict inequality rules out $a=x_p$, including the case
$I_3=\varnothing$. Dividing by $a-x_p$ and using
$x_i\ge x_p$ gives
\[
 j x_p^2\le x_p\sum_{i\in I_3}(c_3-x_i)\le H_3 .\qedhere
\]
\end{proof}

\subsection{The estimate for the averaged head}\label{sec:averaged-estimate}

\begin{proof}[Proof of Lemma~\ref{lem:sparse}]
Subtract $a((\one^\top u)^2-\|u\|_2^2)$ from both sides of
\eqref{eq:test} and divide by $1+a$. Only the first $3m-6$
coefficients $(x_i-a)/(1+a)$ can be nonzero. Arrange them above
the diagonal of a symmetric $m\times m$ matrix $M$ with zero diagonal.
Place the three largest coefficients at $(1,2),(1,3),(2,3)$ in
nonincreasing order. Fill the $3\times(m-3)$ block to their right
in nonincreasing order down successive columns. Set the remaining
entries above the diagonal to zero and reflect across the diagonal.

For every nonnegative vector $u$, the transformed inequality is
\[
 u^\top M u+\delta(\one^\top u)^2\le\|u\|_2^2 .
\]
If $M_{ij}=(x_r-a)/(1+a)$, then $M_{ij}+\delta=x_r/(1+a)$.
Thus the desired inequality is
\[
 \sum_{i<j}M_{ij}(M_{ij}+\delta)\le t(t+\delta).
\]
The claim is immediate if $M=0$. Otherwise, consider
$sM+\delta\one\one^\top$ for $s\ge1$. Its quadratic form attains
its maximum on the unit sphere at a nonnegative vector, since
taking entrywise absolute values cannot decrease the form. The
largest eigenvalue is therefore at most one for $s=1$. It varies
continuously with $s$ and tends to infinity because $M$ has a
positive entry. Choose $s\ge1$ so that the largest eigenvalue
of $sM+\delta\one\one^\top$ is one. Replacing $M$ by $sM$ can
only increase the sum we wish to bound.

Write $M$ for the rescaled matrix. Choose a
nonnegative eigenvector $f$ of $M+\delta\one\one^\top$ for the
eigenvalue one, normalized by $\max_i f_i=1$. Put
$\eta=\delta\sum_i f_i$. Then $Mf=f-\eta\one$. For $i<j$, subtracting
the $j$th equation from the $i$th gives
\[
 (1+M_{ij})(f_i-f_j)
 =\sum_{r\ne i,j}(M_{ir}-M_{jr})f_r\ge0
\]
by the arrangement of $M$. Hence $1=f_1\ge\cdots\ge f_m\ge \eta$.
When $M_{12}=t$ is the only nonzero entry above the diagonal,
$f=(1,1,v,\ldots,v)^\top$ and $\eta=v=1-t$ by \eqref{eq:pur-t}.
In general we will show that $\eta\ge v$. We use the first
equation of $Mf=f-\eta\one$ to bound the sum of squares, then sum
all the equations to bound the remaining linear term by a
multiple of $\eta-v$.

Write $b=M_{12}$, $\xi=M_{13}$ and $e=M_{23}$. For $i=2,3$ we have
$\sum_{j>3}(M_{1j}-M_{ij})\le e$ by telescoping, since
$M_{14}\le e$ and $M_{1,j+1}\le M_{ij}$ for $4\le j<m$.
The row differences above therefore give
\[
 1-f_2\le(\xi-e)f_3+ef_3=\xi f_3,\qquad
 1-f_3\le(b-e)f_2+ef_2=b f_2 .
\]
Adding and using $bf_2+\xi f_3\le1-\eta$ gives $f_2+f_3\ge1+\eta$.

Let $R=\sum_{j>1}M_{1j}$ be the first row sum and
$R'=\sum_{2\le i<j}M_{ij}$ the sum above the diagonal in the
remaining rows. In the first equation
$1-\eta=\sum_{i>1}M_{1i}f_i$, substitute
$f_i=\eta+M_{1i}+\sum_{j>1}M_{ij}f_j$ for each $i>1$.
By symmetry,
\[
 1-\eta=\eta R+\sum_{i>1}M_{1i}^2+
 \sum_{2\le i<j}M_{ij}(M_{1i}f_j+M_{1j}f_i).
\]
We show that the last sum is at least $\sum_{2\le i<j}M_{ij}^2$.
The term for $(2,3)$ is $e(bf_3+\xi f_2)\ge e^2$ since
$b\ge\xi\ge e$ and $f_2+f_3\ge1$.

For each $j>3$, write $C_1\ge C_2\ge C_3$ for the first three
entries of column $j$. Then $f_j=\eta+C_1+C_2f_2+C_3f_3\ge C_1$
and $b C_2+\xi C_3\ge\xi C_2+b C_3$. The two terms with $i=2,3$
therefore satisfy
\[
 \begin{aligned}
 (b C_2+\xi C_3)f_j+C_1(C_2 f_2+C_3 f_3)
 &\ge C_1[C_2(f_2+\xi)+C_3(f_3+b)]\\
 &\ge C_2^2+C_3^2,
 \end{aligned}
\]
since $f_2+\xi\ge1$ and $f_3+b\ge1$ by the row differences.
Consequently $\sum_{i<j}M_{ij}^2\le1-\eta-\eta R$. The first
equation gives $1-\eta=\sum_{j>1}M_{1j}f_j\le R$. Since
$\eta\ge\delta$, we obtain
\[
 \sum_{i<j}M_{ij}(M_{ij}+\delta)
 \le1-\eta-(\eta-\delta)R+\delta R'
 \le(1-\eta)(1-\eta+\delta)+\delta R' .
\]

To bound $\delta R'$, sum the equations $Mf=f-\eta\one$ and
subtract twice the first equation. This gives
\[
 \sum_i f_i-m\eta-2(1-\eta)
 =R-(1-\eta)+\sum_{2\le i<j}M_{ij}(f_i+f_j)
 \ge\tfrac12(1+3\eta)R' .
\]
Indeed, $f_2+f_3\ge1+\eta$, and for $j>3$ we have
$C_2 f_2+C_3 f_3\ge(C_2+C_3)(1+\eta)/2$ and $f_j\ge \eta$.
Since $v\sum_i f_i=B\eta$ and $B-kv=2$, multiplication by $v/2$ gives
\[
 \eta-v=\frac v2\Big(\sum_i f_i-k\eta-2\Big)
 \ge\frac{v(1+3\eta)}4R' .
\]
Thus $v\le \eta\le1$. Since $B\ge2$ and $B\delta=v$, we have
$B(t+1-\eta+\delta)\ge4-v-2\eta\ge4-3\eta$.
Combining this with $(4-3\eta)(1+3\eta)\ge4$ gives
\[
 t(t+\delta)-(1-\eta)(1-\eta+\delta)
 =(\eta-v)(t+1-\eta+\delta)\ge\delta R' .\qedhere
\]
\end{proof}

\subsection{The final comparison}
Proposition~\ref{prop:middle} gives $Q\le\|x\|_2^2+H_3$.
For $m\le16$ we bound this entire expression. For $17\le m\le41$,
we will show that $\Theta_{D_m}(X)-\Theta_{D_m}(\|x\|_1)$ is at
least $3j x_p^2/7$. This leaves only $4j x_p^2/7\le4H_3/7$
to add to $\|x\|_2^2$.
We prove the next proposition in Appendix~\ref{sec:small-head}
for $x_1<0.85$ and in Appendix~\ref{sec:large-head} for $x_1\ge0.85$.

\begin{samepage}
\begin{proposition}\label{prop:heads}
Suppose $\|x\|_1>1$ and \eqref{eq:test} holds with $y=0$ for every
assignment. Then
\begin{align}
 \|x\|_2^2+H_3&\le 1+\frac{\|x\|_1-1}{115}
     &&(4\le m\le16),\label{eq:small-squares}\\
 \|x\|_2^2+\tfrac47H_3&<\Theta_{D_m}(\|x\|_1)
     &&(17\le m\le41).\label{eq:head-large}
\end{align}
\end{proposition}
\end{samepage}

\begin{proposition}\label{prop:constant}
The unique maximizing ordered APPT spectrum is $\lone$ in the lower
range for $4\le m\le41$ and $\lcen$ in the upper range for $4\le m\le16$.
\end{proposition}
\begin{proof}
Suppose a counterexample exists. By Lemma~\ref{lem:transfer}
we may take $y=0$. For this lift $X>1$, so \eqref{eq:one} and
Proposition~\ref{prop:middle} give
$1<Q\le\|x\|_2^2+H_3\le x_1 \|x\|_1\le \|x\|_1^2$. Thus $\|x\|_1>1$.

If $m\le16$, Lemma~\ref{lem:slope} and \eqref{eq:small-squares} give
\[
 1+(X-1)/115<Q\le\|x\|_2^2+H_3\le1+(\|x\|_1-1)/115 ,
\]
contrary to $X\ge \|x\|_1$.

For $m\ge17$ we have $D_m+2\le51(m-2)$ by Lemma~\ref{lem:reference}.
Since $\|x\|_1>1$, $\|x\|_1\ge p x_p$ and $(m-1)x_p\le1$,
\[
 \Theta'_{D_m}(\|x\|_1)\ge\frac{2\|x\|_1+4}{D_m+2}
 \ge\frac{(m-1)(m+4)}{51(m-2)}x_p\ge\frac37 x_p .
\]
Now $d\le D_m$ and $X=\|x\|_1+j x_p$. By \eqref{eq:one}, convexity of
$\Theta_{D_m}$ and \eqref{eq:head-large},
\[
 \begin{aligned}
 Q&\ge\Theta_{D_m}(X)\ge\Theta_{D_m}(\|x\|_1)+\tfrac37 j x_p^2\\
  &>\|x\|_2^2+\tfrac47 H_3+\tfrac37 j x_p^2\ge Q ,
 \end{aligned}
\]
again a contradiction.
\end{proof}

\section{Counterexamples throughout the exceptional interval}
\label{sec:large}

Fix $m\ge10$ and recall that $k=m-2$. We split the exceptional
interval at $4m$, where the candidate of greater purity changes.
By Section~\ref{sec:ranges},
\[
 g=d-\frac1{P_{\mathrm{inn}}}=
 \begin{cases}
  4-36/(d+8) & (n_0(m)\le n<4m),\\
  n/m-\varepsilon & (4m\le n<N_m).
 \end{cases}
\]
For $4m\le n<N_m$ we choose a counterexample from
\eqref{eq:family} for each $n$. Below $4m$ we need only one
endpoint lift $z$ at $n=n_0(m)$ with constant tail and
$P(z)>P(\lone)$.

Scale $z$ so that the tail consists of ones. We pass from $n$ to
$n+1$ by inserting $m$ more ones at the end of the middle block.
The head and tail are unchanged, so Hildebrand's criterion still
holds. The new entries contribute zero to both $X$ and $Q$ in
\eqref{eq:xq}. By Section~\ref{sec:blocks}, $X>1$, whence
\[
 Q>\Theta_d(X)>\Theta_{d+m}(X).
\]
Thus the new lift has greater purity than $\lone$ in dimension
$d+m$. Repeating this construction gives counterexamples through
$n=4m-1$, since $\lone$ has greater purity than $\lcen$ throughout
this range.

\subsection{At least $p$ entries above the minimum}
\label{sec:examples}

We return to the scaling in \eqref{eq:family}, with endpoints
$1\pm\delta$. For $0<\delta<1/m$ and $p\le i\le d-q$, normalizing
$w=w_\delta(i)$ gives an APPT spectrum (Section~\ref{sec:largest}).
The three distinct eigenvalues, in decreasing order, have
multiplicities $(1,i-1,d-i)$. Before normalization, the middle
block of $w$ consists of $i-p$ copies of $1+\delta$ and $d-q-i$
copies of $1-\delta$.

For this family,
\[
 \one^\top w=d+(2i-d)\delta+2t,\qquad
 \|w-\one\|_2^2=d\delta^2+4t(t+\delta).
\]
Solving $d+(2i-d)\delta+2t=d-g$ for real $i$ gives
$i_0=d/2-(g+2t)/(2\delta)$. Since $2q-d\le m$ and $m\delta\le1<g$,
we have $i_0<d-q$. The condition $i_0\ge p$ is equivalent to
$\delta m(n-m+1)\ge g+2t$.

If this condition holds, round $i_0$ to a nearest integer $i$.
Then $p\le i\le d-q$ and $|\one^\top w-(d-g)|\le\delta$.
Proposition~\ref{prop:lift} with $c=1$ and $r=\delta$ now gives
$P(w)>P_{\mathrm{inn}}$ whenever
\begin{equation}\label{eq:round-condition}
 d\delta^2+4t(t+\delta)-g>\frac{\delta^2}{d-g}.
\end{equation}

\subsubsection{The upper part of the interval}
For $4m\le n<N_m$ take $t=t_0+4/k^2$, where
$t_0=m/(2k)$. Then $1/2<t\le11/16$ and
$1/\delta=k+2/(1-t)\le2m$. Hence
$\delta m(n-m+1)\ge(n-m+1)/2>n/m+2\ge g+2t$.
By Lemma~\ref{lem:one-ratio}, the left side of \eqref{eq:round-condition} is
\[
 4J[F(t)-n]+\varepsilon>8J/m^2.
\]
Since $d-g>m^2$ and
$4m^2J=4T(1-T/m)\ge2T\ge2t>1\ge m^2\delta^2$, we have
$\delta^2/(d-g)<4J/m^2$. This proves \eqref{eq:round-condition}.

\subsubsection{The lower endpoint for
  $10\le m\le29$}
Take $n=n_0(m)$, so $d\ge(262m-729)/5=262k/5-41$. Put
$\delta=5/(11k)$, so $t=1-5/(3k)$. Since $g=4-36/(d+8)$,
\[
 (d+8)\frac{d\delta^2+4t(t+\delta)-g}{\delta^2}
 =(d+8)\left(d-\frac{836k}{15}+\frac{352}9\right)+\frac{4356k^2}{25}.
\]
The right side increases with $d$ for $d\ge262k/5-41$. At this
lower bound it is the concave quadratic
$187/3+496k/45-32k^2/75$, which exceeds $48$ at both $k=8$ and
$k=27$. This proves \eqref{eq:round-condition} since $(d+8)/(d-g)<2$.
It remains to check $i_0\ge p$. The function
$m\mapsto(262m-729)/(5m)-m$ is concave and exceeds $18$ at both
$10$ and $29$. Hence $n-m>18$ and
$\delta m(n-m+1)>19\cdot5/11>6>g+2t$.

\subsection{Fewer than $p$ entries above the minimum}
\label{sec:few}

For $m\ge42$ we have $n_0(m)=m$. At $n=m$ there are no middle
entries, so $i=p=d-q$ is the only admissible index in
Section~\ref{sec:examples}. The sum of the entries of $w_\delta(p)$
exceeds $d-g$ by $g+2t-m\delta>\delta$, since $g>2$ and
$m\delta\le1$. Thus the rounding argument no longer applies.

We give a second construction that works for all $m\ge30$ at
$n=n_0(m)$. It has fewer than $p$ entries above the minimum.
To verify Hildebrand's criterion for this family, we need two
bounds for a symmetric matrix with entries in $\{0,1\}$.

\begin{lemma}\label{lem:binary}
Let $B$ be a symmetric $k\times k$ matrix with entries in $\{0,1\}$,
zero diagonal and $e$ ones above the diagonal. If $2e\ge\binom k2$
and $h(h-1)=2e$ with $h>1$, then
\[
 \lambda_{\max}(B)\le h-1,\qquad \|B\one\|_2^2\le2e(h-1).
\]
\end{lemma}
\begin{proof}
Write $d_i$ for the $i$th row sum of $B$. The $i$th row sum of
$B^2+B$ is at most $\sum_{j\ne i}d_j+d_i=2e$. Hence
$\lambda_{\max}(B)^2+\lambda_{\max}(B)\le2e=h(h-1)$, which
proves the first bound.

For the second bound we prove an inequality that is unchanged
when zeros and ones are interchanged off the diagonal. Consider a
symmetric $N\times N$ matrix with entries in $\{0,1\}$, zero
diagonal and row sums $d_i$. Let $a$ and $a'$ be the numbers of
ones and zeros above the diagonal. We claim that if $a,a'\le e$, then
\[
 \sum_i d_i(N-1-d_i)\ge\frac{4aa'}{N+h-1}.
\]
For $B$ we have $a=e$ and $a'=\binom k2-e\le e$ by hypothesis.
Since $2a'=k(k-1)-h(h-1)$, the claim gives
\[
 \|B\one\|_2^2=\sum_i d_i^2
 \le 2e(k-1)-\frac{4ea'}{k+h-1}=2e(h-1).
\]

We prove the claim by induction on $N$. It is immediate for $N=1$.
For fixed $N$ and $a$, minimizing the left side is equivalent to
maximizing $\sum_i d_i^2$, since $\sum_i d_i=2a$. Choose a maximizing
matrix and a row $i$ of largest sum. If its entry in column
$j\ne i$ is zero, then row $j$ must be zero. Otherwise moving a
one from $(j,t)$ to $(j,i)$ and its transpose from $(t,j)$ to
$(i,j)$ increases the sum of squares by $2(d_i-d_t+1)>0$.

Thus some row is zero or has all off-diagonal entries one.
Interchanging zeros and ones off the diagonal replaces $d_i$ by
$N-1-d_i$ and swaps $a$ and $a'$, preserving both sides of the
claim. We may therefore assume that a row is zero. Deleting it
and its column leaves $a$ unchanged, reduces $a'$ by $N-1$ and
leaves all other row sums unchanged. The induction hypothesis gives
\[
 \begin{aligned}
 \sum_i d_i(N-1-d_i)
 &\ge 2a+\frac{4a(a'-N+1)}{N+h-2}\\
 &=\frac{4aa'}{N+h-1}
   +\frac{4a(e-a)}{(N+h-2)(N+h-1)}
 \ge\frac{4aa'}{N+h-1},
 \end{aligned}
\]
where the equality uses $a+a'=\binom N2$ and $2e=h(h-1)$.
\end{proof}

Now let $m\ge30$ and $n=n_0(m)$, the least integer $n\ge m$
such that $d\ge28m+570$. Choose $e$ to be the least integer with
\[
 2e\ge\binom k2,\qquad 2e\ge19k+12,
\]
and define $h>1$ by $h(h-1)=2e$. The first inequality lets us
apply Lemma~\ref{lem:binary}. We use the second to compare
purities. For $28\le k\le39$ we have $19k+12>\binom k2$.
For $k\ge40$ this inequality reverses.

We scale the smallest entry to one. In the notation of
Section~\ref{sec:scaled}, take $y=0$ and let $x$ consist of $b$,
$r=2k+e$ copies of $c$ and zeros. With $b$ at $(1,2)$, at most
$2k$ copies of $c$ fit in the first two rows. Thus at least $e$
copies lie in the last $k\times k$ block, where we can apply
Lemma~\ref{lem:binary}. Put
\[
 c=\frac{12}{31(h-1)},\qquad
 R=k+\frac{2ce}{1-c(h-1)}=k+\frac{12h}{19},\qquad b=1-2c^2R .
\]
We choose $b$ by considering the arrangement in which every entry
of the upper right $2\times k$ block equals $c$. We will show that
our bound on the quadratic form in \eqref{eq:test} remains valid
when some copies of $c$ move to the last block.

\begin{proposition}\label{prop:example}
For $m\ge30$ and $n=n_0(m)$, normalizing
\[
 z=\big(1+2b,(1+2c)^{[r]},1^{[d-r-1]}\big)
\]
gives an APPT spectrum of purity greater than $P(\lone)$.
\end{proposition}
\begin{proof}
Since $k\ge28$, we have $272\le e<\binom k2\le2e=h(h-1)$.
Hence $23<h<k<3h/2$. It follows that $R<3h$, $c<1/36$,
$c(k-1)<2/3$ and $b>c$. Exactly $1+r=p-\binom k2+e<p$
entries exceed the minimum. Hence $x_p=0$ and all middle
entries equal one. Since \cite[Lemma~4.1]{Purity} requires at least
$p$ entries above the minimum, we verify \eqref{eq:test} directly.

Fix an assignment and take $x_{12}=b$ by symmetry. If the
upper right $2\times k$ block contains $s$ zeros, the lower
right $k\times k$ block contains $e+s$ copies of $c$ above
the diagonal. Reflect these entries across the diagonal and
set the diagonal entries to zero. Write the resulting symmetric
matrix as $cB$.

Write the test vector as $(u,w)$ with $u=(u_1,u_2)^\top$ and
$w\in\mathbb R^k$. Since $\lambda_{\max}(cB)\le c(k-1)<2/3$,
\eqref{eq:test} holds for $u=0$. Otherwise, by homogeneity we
may assume $\|u\|_2=1$. For $1\le i\le k$, let $v_i$ be the sum of the
$u_j$ with $j\in\{1,2\}$ and $x_{j,i+2}=c$. By Cauchy--Schwarz, $v_i^2$
is at most the number of copies of $c$ in column $i$ of the
upper right block. Thus
\[
 |v_i|\le\sqrt2,\qquad \|v\|_2^2\le2k-s.
\]
Since $2bu_1u_2\le b$ and $1-b=2c^2R$, it suffices for
\eqref{eq:test} to prove
\[
 2cv^\top w+cw^\top Bw-\|w\|_2^2\le2c^2R .
\]

For fixed $u$ the left side attains its maximum on $\mathbb R^k$
since $\lambda_{\max}(cB)<1$. At a maximizer $w$, setting the
gradient equal to zero gives $w=cv+cBw$. Each row of $B$ has at
most $k-1$ ones, so
\[
 \max_i|w_i|\le\frac{\sqrt2\,c}{1-c(k-1)}\le3\sqrt2\,c.
\]
Replace any $s$ ones above the diagonal of $B$ and their reflections
by zeros to obtain $B_0$. Since $B-B_0$ has $2s$ nonzero entries
and $c<1/36$, we have
\[
 cw^\top(B-B_0)w\le 2cs\max_i|w_i|^2
 \le36c^3s\le c^2s .
\]
Put $a=w-cv$. Since $2cv^\top w-\|w\|_2^2=c^2\|v\|_2^2-\|a\|_2^2$
and $\|v\|_2^2\le2k-s$, the terms involving $s$ cancel, giving
\[
 2cv^\top w+cw^\top Bw-\|w\|_2^2
 \le 2kc^2+cw^\top B_0w-\|a\|_2^2.
\]
Now $B_0$ has exactly $e$ ones above the diagonal. By
Lemma~\ref{lem:binary} and $|v_i|\le\sqrt2$,
\[
 \lambda_{\max}(B_0)\le h-1,\qquad
 v^\top B_0v\le4e,\qquad \|B_0v\|_2^2\le2\|B_0\one\|_2^2\le4e(h-1).
\]
Substituting $w=cv+a$ and completing the square in $a$ gives
\[
 \begin{aligned}
 cw^\top B_0w-\|a\|_2^2
 &\le c^3v^\top B_0v+2c^2(B_0v)^\top a-[1-c(h-1)]\|a\|_2^2\\
 &\le 4ec^3+\frac{4e(h-1)c^4}{1-c(h-1)}
 =\frac{4ec^3}{1-c(h-1)}=2c^2(R-k).
 \end{aligned}
\]
This proves \eqref{eq:test} for every assignment.

It remains to show $Q>\Theta_d(X)$ by \eqref{eq:one}. Since
the only nonzero entries of $(z-\one)/2$ are $b$ and $r$ copies
of $c$, \eqref{eq:xq} gives
\[
 \begin{alignedat}{2}
 X&=b+rc     &\quad&=1+c(r-2cR)>1,\\
 Q&=b^2+rc^2 &\quad&=1+c^2(r-4R+4c^2R^2).
 \end{alignedat}
\]
Here $2cR<h/6<r$ since $c<1/36$ and $R<3h$.
Since $d\ge28m+570\ge1410$, we have $(d+8)/(d+2)<236/235$.
It therefore suffices to prove
\[
 (d+2)(r-4R+4c^2R^2)
 >(r-2cR)\left[6/c+\tfrac{236}{235}(r-2cR)\right].
\]
For fixed $h$ use the bounds
\[
 R\le\frac{(h-1)(h+12)}{19},\qquad 19d\ge56e+11530 .
\]
The first follows from $19k\le2e-12$. For $k\le39$ we have
$2e\le19k+13$ and $d\ge28k+626$,
which give the second bound. For $k\ge40$, use
$2e\le k(k-1)/2+1$ and $d=(k+2)^2$. The difference
$19d-56e-11530$ is then at least $5(k-40)^2+490(k-40)+118$.

Now $r=e+2R-24h/19$ and
\[
 4c^2R\le\frac{576(h+12)}{31^2\cdot19(h-1)}<1.
\]
Thus $r-4R+4c^2R^2$ has derivative $-2+8c^2R<0$ with respect
to $R$, whereas $r-2cR$ increases. It suffices to take $R$ at its
upper bound. We may also take $d$ at its lower bound, since proving
the inequality there forces the coefficient of $d$ to be positive.

At these bounds, $19(d+2)=56e+11568$, $19r=23e-24$,
$19(r-4R)=15e+24-48h$ and $2cR=24(h+12)/(31\cdot19)$.
Substituting $2e=h(h-1)$ and subtracting the right side from
the left gives a quartic in $h-23$. Its coefficients in descending
order exceed $0$, $0$, $28$, $-155$ and $240$, respectively.
Since $h>23$, the difference exceeds
$28(h-23)^2-155(h-23)+240>0$, as required.
\end{proof}

\subsection{Proof of the Main Theorem}\label{sec:conclusion}
As explained in Section~\ref{sec:previous}, the case $m=2$ follows
from \eqref{eq:two-values} and the results of Johnston \cite{Johnston}
and of Song and Chen \cite{SC}. The case $m=3$ was proved in
\cite[Theorem~A and Corollary~1.1]{Qutrit}.

It remains to consider $m\ge4$. By Section~\ref{sec:endpoint},
a maximizer exists and every maximizing ordered APPT spectrum
is a normalized endpoint lift.

First suppose $(m,n)$ lies outside the exceptional interval.
In the lower range $d<4m^2-9$, we have $m\le41$ because
$n_0(m)=m$ for $m\ge42$. Proposition~\ref{prop:constant} gives
$\lone$ as the unique maximizing ordered spectrum. In the upper
range $d\ge4m^2-9$, the unique maximizing ordered spectrum is
$\lcen$, by Proposition~\ref{prop:constant} for $m\le16$ and
Proposition~\ref{prop:upper} for $m\ge17$. Since both candidates
are AS spectra and every AS state is APPT, the same uniqueness
holds for AS spectra.

Now suppose $m\ge10$ and $n_0(m)\le n<N_m$. For $4m\le n<N_m$,
Section~\ref{sec:examples} gives an APPT spectrum with purity
strictly greater than $P(\lcen)$. For $n_0(m)\le n<4m$, it suffices
to exceed $P(\lone)$ at $n=n_0(m)$ and increase the multiplicity
of the minimum as at the start of Section~\ref{sec:large}.
Section~\ref{sec:examples} gives such a spectrum for $10\le m\le29$
and Proposition~\ref{prop:example} for $m\ge30$. This covers the
entire exceptional interval.\qed

\appendix
\section{Estimates for the head}\label{sec:heads}

Fix $4\le m\le41$. We prove Proposition~\ref{prop:heads} by
contradiction. Suppose $\|x\|_1>1$ and \eqref{eq:test} holds with
$y=0$ for every assignment, but the claimed bound fails. Put
$b=x_1$ and recall that $k=m-2$.
For $b<0.85$ we use the three largest entries to bound the sum
of squares. In the case $b\ge0.85$ we isolate $b$ and replace the
rectangular block to its right by a constant block.

For $17\le m\le41$, put $L=D_m+2$. We have $L\le51k$ by
Lemma~\ref{lem:reference} and $L\le1683$ by the definition of $D_m$.
Indeed, $D_m<28m+570$ for $m\le39$, and $D_{40}=1680$, $D_{41}=1681$.

For $h\in\{2,3\}$, let $r=m-h$ and recall $I_h$, $c_h$ and
$H_h$ from Section~\ref{sec:averaging}. Since $I_3\subseteq I_2$,
we have $c_3\le c_2$. Thus each term of $H_3$ is at most the
corresponding term of $H_2$, and the additional terms of $H_2$
are nonnegative. Hence $0\le H_3\le H_2$.

Fix $h$ and write $c=c_h$. Place the largest $\binom h2$ entries
of $x$ at $(i,j)$ with $1\le i<j\le h$. Use the next $hr$ entries
to fill the $h\times r$ block to their right in nonincreasing order
down successive columns $C_1,\ldots,C_r$. Place the remaining
entries $(x_i)_{i\in I_h}$ in any order above the diagonal of
a symmetric $r\times r$ matrix $Z$ with zero diagonal. Then $c$
is the largest entry of $Z$ and
$\sum_{i<j} Z_{ij}^2+H_h=c\sum_{i<j}Z_{ij}$.

The all-ones vector in \eqref{eq:test} gives $\|x\|_1\le m/2$.
Write a general test vector as $(f,\psi)$ with $f\in\mathbb R^h$
and $\psi\in\mathbb R^r$ both entrywise nonnegative.
Put $\pi_j=f^\top C_j$. The rectangular block contributes
$2\pi^\top\psi$ to the left side of \eqref{eq:test}. Completing
the square in $\psi$ gives
\begin{equation}\label{eq:column}
 \|\pi\|_2^2-\|\psi-\pi\|_2^2+\psi^\top Z\psi
 \le\|f\|_2^2-2\sum_{1\le i<j\le h}x_{ij}f_if_j .
\end{equation}

\subsection{The case $b<0.85$}\label{sec:small-head}

Take $h=3$ and place $b$, $\xi=x_2$ and $e=x_3$ at
$(1,2),(1,3),(2,3)$, respectively. Put $S=b+\xi+e$ and
$\tau=r^{-1}\sum_{i<j}Z_{ij}$. Then
\[
 Q':=\|x\|_2^2+H_3=b^2+\xi^2+e^2+\sum_j\|C_j\|_2^2+rc\tau.
\]
Since $Q'$ bounds both left sides in Proposition~\ref{prop:heads}
from above, our assumption and \eqref{eq:one} give
\begin{equation}\label{eq:head-lower}
 Q'-1>\frac{\|x\|_1-1}{115}\quad(m\le16),\qquad
 L(Q'-1)\ge(\|x\|_1-1)(\|x\|_1+5)\quad(m\ge17).
\end{equation}
We will contradict these bounds by choosing $f$ according to $S$.

\subsubsection{The contribution of the last block}
Set $\omega=1-2\tau$ and $u=\tau+3c$. Since the entries of $Z$
above the diagonal are the smallest $\binom r2$ entries of $x$,
$2\tau\le(r-1)\|x\|_1/p\le(r-1)/(m-1)<1$. Thus $\omega>0$.
Each entry of each $C_j$ is at least $c$, so $\|x\|_1\ge S+ru$.

Put $K=(\sum_i f_i)^2$. Since $\pi_j\ge c\sqrt K$, the choice
$\psi=\pi+c\sqrt K(1/\omega-1)\one$ gives
$\psi_j\ge c\sqrt K/\omega$. Using $\one^\top Z\one=r(1-\omega)$,
we obtain
\[
 \psi^\top Z\psi-\|\psi-\pi\|_2^2
 \ge rKc^2\left[\frac{1-\omega}{\omega^2}
              -\left(\frac1\omega-1\right)^2\right]
 =rKc^2(1/\omega-1).
\]
Thus \eqref{eq:column} gives
\begin{equation}\label{eq:three-test}
 \sum_j\pi_j^2+rKc^2(1/\omega-1)
 \le\|f\|_2^2-2(bf_1f_2+\xi f_1f_3+ef_2f_3).
\end{equation}
For $K\ge3$ put $R_K=cu-Kc^2/\omega$, which is nonincreasing
in $K$. If $S>1.2$, we take $K=(1+S)^2>4.8$. Otherwise we take
$K=9$ and divide \eqref{eq:three-test} by three. The two cases
require the following bounds on $R_{4.8}$ and $R_3$.
\begin{equation}\label{eq:block-slopes}
 R_3\le\frac u{66},\qquad R_{4.8}\le\frac u{120},\qquad
 R_{4.8}\le u\left(\frac1{264}+\frac u{55}\right).
\end{equation}
The bounds are immediate if $u=0$ or $u\ge1/2$, since then
$R_K\le R_3=c\tau(1-2u)/\omega\le0$.
For $0<u<1/2$, put $s=\sqrt{1-6u/K}$. Using $\omega=1-2u+6c$
and completing the square gives
\[
 \frac{36}{K}R_K
 =(1-2u)(1-s)^2-\frac{(s\omega-(1-2u))^2}{\omega}.
\]
Since $1-s=6u/[K(1+s)]$, we obtain
\[
 \frac{R_K}{u}\le\frac{u(1-2u)}{K(1+s)^2}.
\]
For $K=3$ the right side is $s^2(1-s)/[6(1+s)]$. Its derivative
with respect to $s$ has the sign of $1-s-s^2$ on $(0,1)$.
Thus the maximum occurs at
$s=(\sqrt5-1)/2$ and equals $(5\sqrt5-11)/12<1/66$.

For $K=4.8$ the function $(1+s)^2=(1+\sqrt{1-5u/4})^2$ is
concave in $u$. Comparing its endpoint values on $[0,1/2]$ with
those of $4-3u$ gives $(1+s)^2\ge4-3u$. Hence
\[
 \frac{R_{4.8}}{u}\le\frac{u(1-2u)}{4.8(4-3u)}.
\]
Comparing this last fraction with $1/120$ and $1/264+u/55$
reduces the two remaining bounds in \eqref{eq:block-slopes} to
\[
 25u^2-14u+2\ge0,\qquad 239u^2-97u+10\ge0,
\]
respectively. Both quadratics have negative discriminant.

\subsubsection{The case $S>1.2$}
Take $f=(1,b+e/2,\xi+e/2)^\top$, so
$K=(1+S)^2$. Since $f_2\ge1/2$ and $f_3\ge3e/2$, the right side
of \eqref{eq:three-test} is
$1-b^2-\xi^2+e^2/2-2ef_2f_3\le1-b^2-\xi^2-e^2$.
For $w_1\ge w_2\ge w_3\ge0$, we have
\[
 f^\top w\ge w_1+\tfrac12(w_2+w_3)\ge\|w\|_2
\]
by $f_2\ge f_3$, $f_2+f_3=S$ and $w_1(w_2+w_3)\ge w_2^2+w_3^2$.
Applying this to $C_j-c\one$ and using $\sqrt K\ge\sqrt3$ gives
\[
 \pi_j^2\ge(\|C_j-c\one\|_2+c\sqrt K)^2\ge\|C_j\|_2^2+(K-3)c^2 .
\]
Using \eqref{eq:three-test} and $K=(1+S)^2>4.8$ gives
\[
 Q'-1\le r[c\tau-(K-3)c^2-Kc^2(1/\omega-1)]
 =rR_K\le rR_{4.8}.
\]
Since $\|x\|_1>1.2+ru$, the bound $R_{4.8}\le u/120$ contradicts
$Q'-1>(\|x\|_1-1)/115$ for $m\le16$. For $m\ge17$ we have
$L\le51k\le55r$, so \eqref{eq:block-slopes} gives
\[
 L(Q'-1)\le ru(1683/264+ru)<(\|x\|_1-1)(\|x\|_1+5)
\]
since $1683/264<6.4$. This again gives a contradiction.

\subsubsection{The case $S\le1.2$}
Put $z=(b-\xi-e)_+$ and
$f=(1+z/2,1+z/2,1-z)^\top$. Since $0\le z\le b<0.85$, the entries
of $f$ are positive and nonincreasing, with mean one.
Thus $\pi_j\ge W_j:=\one^\top C_j$ by Chebyshev's sum inequality.
Also
\[
 3\sum_j\|C_j\|_2^2-\sum_j W_j^2\le2e^2 .
\]
Indeed, $3\|C_j\|_2^2-W_j^2$ is the sum of the three squared pairwise
differences in $C_j$, at most twice the square of its range.
These ranges sum to at most $e$ because the first column starts
at $x_4\le e$ and the smallest entry of each column is at least
the largest entry of the next.

In \eqref{eq:three-test} we have $K=9$ and
$2z(\xi+e)=z(S-z)$. Substitution gives
\[
 3\sum_j\|C_j\|_2^2-2e^2+9rc^2(1/\omega-1)
 \le3-2S-Sz(2-z)/4-3z^3/4 .
\]
Divide by three and use the definition of $Q'$. Since $u=\tau+3c$,
the contribution of the last block is
\[
 rc\tau-3rc^2(1/\omega-1)=r(cu-3c^2/\omega)=rR_3.
\]
Since $(b-\xi)^2-z^2\le2e(b-\xi)$ and $\xi\ge e$, we have
$2(b^2+\xi^2+5e^2/3)\le S^2+z^2$. Moreover, $z=(2b-S)_+$
and $0\le z(2-z)\le1$, so $z(2-z)(3z-S)\le(6b-4S)_+$.
Combining these inequalities gives
\[
 \begin{aligned}
 Q'-1 &\le rR_3-\frac{2S}3+\frac{S^2}2+\frac{z(2-z)(3z-S)}{12}\\
 &\le rR_3-\frac{S(1-S)}2-\min\left\{\frac S6,\frac{S-b}2\right\}.
 \end{aligned}
\]
Since $b<0.85$ and $S\le1.2$, we have
$\min\{S/3,S-b\}\ge(S-0.85)_+$. Now use $R_3\le u/66$
and $ru\le \|x\|_1-S$ to obtain
\[
 \frac{\|x\|_1-1}{66}-\frac5{88}< Q'-1
 \le\frac{\|x\|_1-S}{66}-\frac{S(1-S)+(S-0.85)_+}{2}.
\]
For the lower bound, use \eqref{eq:head-lower}. If $m\le16$, then
$\|x\|_1\le8$. If $m\ge17$, then $L\le1683$ and
the minimum of $(\|x\|_1-1)(\|x\|_1+5)/1683-(\|x\|_1-1)/66$ is $-169/2992>-5/88$.
In particular $S>1/6$, since otherwise $Q'\le S^2+e\|x\|_1\le(1+2\|x\|_1)/36$
would contradict the lower bound for $\|x\|_1\le41/2$.

Cancelling $\|x\|_1/66$ gives
\[
 \frac{S(1-S)+(S-0.85)_+}{2}+\frac{S-1}{66}<\frac5{88}.
\]
The left side is concave on each side of $0.85$ and is at least
$5/88$ at $S=1/6,0.85,1.2$, a contradiction.

\subsection{The case $b\ge0.85$}\label{sec:large-head}

Take $h=2$, so $r=k$. Write $C_i=(U_i,V_i)^\top$ with
$U_i=x_{2i}$ and $V_i=x_{2i+1}$ for $1\le i\le k$. Thus
$U_i\ge V_i\ge c$. Let $U$ and $V$ be the column vectors with
these entries.

\subsubsection{Making the rectangular block constant}
Replace each $C_i$ by $(c,c)^\top$ and increase $b$ by $\rho\ge0$
so that
\[
 \rho(2b+\rho)=\|U\|_2^2+\|V\|_2^2-2kc^2\le2b\sum_i(U_i+V_i-2c).
\]
This replacement preserves the sum of squares and $H_2$.
The sum of the entries decreases by
$\sum_i(U_i+V_i-2c)-\rho\ge0$. We use $x$ for the original vector
of head parameters. For the modified vector, we need to test
\eqref{eq:test} only at $(1,1,2cw)$, where $w\in\mathbb R^k$
and $w_i\ge1$ for all $i$. For any arrangement of $Z$, this gives
\begin{equation}\label{eq:flat-test}
 1-b-\rho\ge2c^2\big[k-\|w-\one\|_2^2+w^\top Zw\big].
\end{equation}

We derive \eqref{eq:flat-test} by averaging tests for the original
head. First take $f=(1,1)^\top$ and $\psi=\pi$ in
\eqref{eq:column}. This gives
\[
 0.3\ge2(1-b)\ge\|U+V\|_2^2\ge
 \max\{\rho(2b+\rho),(U_1+c)^2+4(k-1)c^2\}.
\]
Thus $\rho\le1/6$ and $kc(U_1+c)\le0.3k/(4\sqrt{k-1})<1/2$
since $2\le k\le39$. Write $z_i=U_i+V_i-2c$ and $\bar z$ for
their mean. Factoring $U_i^2-c^2$ and $V_i^2-c^2$ gives
$\rho(2b+\rho)\le k(U_1+c)\bar z$, so $\bar z\ge3\rho c$.

Now take $f=(1,1-\rho)^\top$, so $\pi=U+(1-\rho)V$.
Since $U_i\ge V_i\ge c$, we have
\[
 \pi_i^2-U_i^2-V_i^2\ge2(1-2\rho)U_iV_i\ge2(1-2\rho)(c^2+cz_i),
 \qquad \pi_i\ge(1-\rho)(2c+z_i).
\]
As $(1-2\rho)(1+3\rho)\ge1$, summing the first inequality gives
$\|\pi\|_2^2\ge\rho(2b+\rho)+4kc^2$.
Since \eqref{eq:test} holds for every assignment, we may permute
the columns $C_i$ while keeping $Z$ fixed. Average over these
permutations. The bound $\pi_i\ge(1-\rho)(2c+z_i)$ gives a mean
of at least $2c$ for each $\pi_i$. For $i\ne j$, use
$(2c+z_i)(2c+z_j)\ge4c^2+2c(z_i+z_j)$ before averaging.
This bounds the mean of $\pi_i\pi_j$ from below by
$4(1-2\rho)(c^2+c\bar z)\ge4c^2$.
Taking $\psi=\pi+2c(w-\one)$, the mean of $\psi^\top Z\psi$ is
therefore at least $4c^2w^\top Zw$ since $w_i\ge1$ for all $i$
and $Z$ has zero diagonal. The right side of \eqref{eq:column} is
$2(1-b-\rho)+\rho(2b+\rho)$. Cancelling $\rho(2b+\rho)$ from the
two sides of the averaged inequality gives \eqref{eq:flat-test}.

\subsubsection{A constant test vector}
Write $D=1-b-\rho$. Taking $w=\tfrac32\one$ in \eqref{eq:flat-test}
shows $D\ge0$. If $c=0$, then $\|x\|_2^2+H_2=(1-D)^2\le1$,
a contradiction. Thus $c>0$. List the entries of $Z/c$ above the
diagonal as $1=a_1\ge a_2\ge\cdots\ge0$ and put
\[
 v=1/c,\qquad e=\sum_i a_i,\qquad \sigma=(2k+e)/k .
\]
The same test gives
\begin{equation}\label{eq:constant-test}
 0.15\ge D\ge\frac{k}{v^2}\left(1.5+\frac{9(\sigma-2)}{v}\right).
\end{equation}
The entries of the modified vector sum to
$1-D+k\sigma/v\le \|x\|_1$, and
\[
 \|x\|_2^2+H_2=(1-D)^2+\frac{k\sigma}{v^2}>1 .
\]
Since $c=1/v\le1$ and $0\le D\le0.15$, this gives
$1-D+k\sigma/v>1$.

The constant test vector suffices to rule out $m\le16$. For
$m\ge17$ it will give bounds on $v$ for the next test. Put
\[
 \kappa=\begin{cases}
 1/115 & (m\le16),\\
 1/288+\sigma/(51v) & (m\ge17).
 \end{cases}
\]
We have $\|x\|_2^2+H_2>1+\kappa(\|x\|_1-1)$. For $m\le16$ this
follows from $H_3\le H_2$ and the failure of \eqref{eq:small-squares}.
For $m\ge17$ use the failure of \eqref{eq:head-large} and
\[
 \frac{\Theta_{D_m}(\|x\|_1)-1}{\|x\|_1-1}\ge\frac{\|x\|_1+5}{L}
 \ge\frac{5.85}{1683}+\frac{\sigma}{51v}>\kappa .
\]
Moreover, $\kappa<1/60$ since $k\sigma/v\le \|x\|_1-1+D<m/2$ and
$m/k\le17/15$ when $m\ge17$. Substituting
$\|x\|_2^2+H_2=(1-D)^2+k\sigma/v^2$ and
$\|x\|_1\ge1-D+k\sigma/v$ into the bound involving $\kappa$ gives
\[
 D(2-\kappa-D)<(1-\kappa v)\frac{k\sigma}{v^2}.
\]
Using the lower bound on $D$ from \eqref{eq:constant-test} in
the first factor on the left gives
\begin{equation}\label{eq:common-test}
 (2-\kappa-D)\left(1.5+\frac{9(\sigma-2)}{v}\right)
 < (1-\kappa v)\sigma.
\end{equation}

For $m\le16$ we have $\kappa=1/115$ and $2\le\sigma\le(k+3)/2\le8.5$.
With $D$ and $v$ fixed, \eqref{eq:common-test} is affine in $\sigma$.
It fails at $\sigma=2$, so it must hold at $\sigma=8.5$.
Also $D(2-D)v^2<k\sigma\le119$, whence
$vD<\sqrt{119(0.15)/1.85}<25/8$.
Since $58.5(2-\kappa-D)-1.5vD>103$, we obtain the contradiction
\[
 8.5>1.5(2-\kappa)+103/v+8.5\kappa v
 \ge1.5(2-\kappa)+2\sqrt{103\cdot8.5\kappa}>8.5.
\]

For $m\ge17$, \eqref{eq:constant-test} gives $v^2\ge10k>144$.
Using $2-\kappa-D>11/6$ in \eqref{eq:common-test} gives
\[
 \sigma\left(a-\frac{\sigma}{51}\right)>
 \frac{11}4(1-12/v)>0,\qquad a=1-\frac{33}{2v}-\frac v{288}.
\]
In particular $a>0$. Completing the square in $\sigma$ and using
the arithmetic--geometric mean inequality gives
\[
 51a^2>11(1-12/v)=11\left(a+\frac9{2v}+\frac v{288}\right)
 \ge11(a+1/4).
\]
Thus $a>4/11$, or equivalently $7v-363/2-11v^2/288>0$.
This quadratic is negative at $31$ and $160$ and attains its
maximum between them. Hence $31<v<160$.

\subsubsection{The quadratic comparison for
  $17\le m\le41$}
We now use the full bound in \eqref{eq:head-large}. Put
\[
 s=vD/2,\qquad u=(2k+e-2s)/L,\qquad
 R=v^2H_2=\sum_i a_i(1-a_i).
\]
Then $0\le s\le3v/40$. The entries of the modified vector sum
to $1-D+k\sigma/v=1+cLu$, which lies in $(1,\|x\|_1]$.
Since $\Theta_{D_m}$ is increasing on $[1,\infty)$ and
$H_3\le H_2$, the failure of \eqref{eq:head-large} gives
\[
 \Theta_{D_m}(1+cLu)\le\|x\|_2^2+\tfrac47H_2
 =(1-D)^2+c^2\big(2k+e-\tfrac37R\big).
\]
Multiplying by $v^2$ and using \eqref{eq:one}, we obtain
\[
 \begin{aligned}
 \Phi(u,s)&:=(L+6)u^2+(6v-L)u+(4v-2)s-4s^2\\
 &=v^2[\Theta_{L-2}(1+cLu)-(1-D)^2]-2k-e\le-\tfrac37R .
 \end{aligned}
\]
The term $-3R/7$ will compensate for the error in estimating
the partial sums of the $a_i$ in the next test.

\subsubsection{A test vector with at most three distinct entries}
Let $H$ be the largest integer with $\binom H2\le e$.
The choice of $c$ in Section~\ref{sec:few} suggests the following
model case. Suppose $Z$ vanishes outside its leading $H\times H$
block, all off-diagonal entries in that block equal $c$, and
$c(H-1)=12/31$. Adding $\tau$ to the first $H$ entries of $\one$
then gives $k+H[12(1+\tau)^2/31-\tau^2]$ inside the brackets
in \eqref{eq:flat-test}. This expression is largest at $\tau=12/19$.

For general $Z$ we take $\tau=0.63$. Set $w_i=1+\tau$ for $i\le H$,
$w_{H+1}=1+\gamma$ if $H<k$, and all remaining entries equal to one.
To complete the square in $H$ below, take $(H_0,\gamma)=(26,1/3)$
for $H\le26$ and $(27,3/10)$ for $H\ge27$. Write
$\eta=2(1+\tau)(1+\gamma)$ and $\beta=(1+\tau)(\tau-\gamma)$.

Recall that $p_j=\binom j2$. Set $a_i=0$ for $i>p_k$ and write
$A_j=\sum_{i\le j}a_i$. Then $A_j\ge\min\{j,e\}-R$ for every
$j\ge1$, since the $a_i$ are nonincreasing and
\[
 R\ge a_j\sum_{i\le j}(1-a_i)+(1-a_j)\sum_{i>j}a_i
   =j a_j+(1-a_j)e-A_j .
\]
Place the first $p_H$ entries in the leading $H\times H$
block of $Z/c$, where the products $2w_iw_j$ equal $\eta+2\beta$.
Place the next $H$ in column $H+1$ if $H<k$, where the products
equal $\eta$. All other products are at least $2$.
Using $p_H\le e<p_{H+1}$ and $2\beta+\eta-2=2(1+\tau)^2-2<10/3$
gives
\[
 vw^\top Zw\ge2e+2\beta A_{p_H}+(\eta-2)A_{p_{H+1}}
 \ge\eta e+\beta H(H-1)-\tfrac{10}3R .
\]
Since $\|w-\one\|_2^2\le\tau^2H+\gamma^2$ even when $H=k$,
\eqref{eq:flat-test} gives
\[
 v^2s\ge vk+\eta e+\beta H(H-1)-v(\tau^2H+\gamma^2)-10R/3 .
\]
We chose $\gamma$ so that $\beta-1/2$ is negative for $H\le26$
and positive for $H\ge27$. Thus
\[
 \begin{aligned}
 \beta H(H-1)-v\tau^2H
 &\ge(\beta-\tfrac12)H_0(H_0-1)+\tfrac12 H^2-(\tfrac12+v\tau^2)H\\
 &\ge(\beta-\tfrac12)H_0(H_0-1)-\tfrac12(\tfrac12+v\tau^2)^2 .
 \end{aligned}
\]
Substituting $e=Lu+2s-2k$ gives
\[
 \begin{aligned}
 (v^2-2\eta)s&\ge \eta Lu+q_v-10R/3,\\
 q_v&=k(v-2\eta)+(\beta-\tfrac12)H_0(H_0-1)
 -v\gamma^2-\tfrac12(\tfrac12+v\tau^2)^2 .
 \end{aligned}
\]

\subsubsection{Reduction to three points}
We now use only the bounds on $\Phi(u,s)$ and $(v^2-2\eta)s$,
so we may treat $k$ and $L$ as real parameters. First we show
that, keeping $Lu$ fixed, we can increase $L$ or decrease $k$
until $(k,L)$ lies on one of the two segments joining successive
points in
\begin{equation}\label{eq:dimension-lines}
 (15,987),\qquad (30,1459.5),\qquad (38+1/28,1683).
\end{equation}
The two slopes are $63/2$ and $2086/75$. For $17\le m\le29$
the first segment has height at least $47m+2\ge L$ at $k=m-2$.
For $30\le m\le40$, the value $L=m(n_0(m)-1)+2$ increases by at
least $41$ per step while $n_0(m)$ is constant, faster than either
segment. Thus it suffices to compare the heights with $L$ at the
right endpoints $m=31,33,35,37,40$ of these intervals. Substitution
gives a height at least $L$ in each case. At $m=31$ it equals $L$,
and at $m=40$ it equals $L+1/150$. For $m=41$ we have
$(k,L)=(39,1683)$.

We preserve the bounds on $\Phi(u,s)$ and $(v^2-2\eta)s$ as
follows. Increase $L$ with $Lu$ fixed. The bound on $s$ is unchanged, while
$\Phi(u,s)$ decreases since both $6vu$ and
$(L+6)u^2=(1/L+6/L^2)(Lu)^2$ decrease. For $k=39$ reduce $k$ to
$38+1/28$. This decreases $q_v$ since $v>2\eta$.

Set $\Lambda_v=v^2-2\eta>v^2-9$ and $s_0=(\eta Lu+q_v)/\Lambda_v$.
Then $s_0-s\le10R/[3(v^2-9)]$. Also
$0<\partial_s\Phi(u,s)=4v-2-8s\le4v-2$ since
$s\le3v/40$ and $v>31$. By concavity in $s$,
\[
 \Phi(u,s_0)\le\Phi(u,s)+\partial_s\Phi(u,s)(s_0-s)
 \le\left[-\frac37+\frac{10(4v-2)}{3(v^2-9)}\right]R\le0 .
\]
The last inequality follows from
$9(v^2-9)-70(4v-2)=28+(v-31)(9v-1)>0$.

Now fix the resulting $u$, as well as $v$ and $\gamma$.
Since $s_0$ is affine in $(k,L)$, the only nonlinear term in
$\Phi(u,s_0)$ is $-4s_0^2$. Thus $\Phi(u,s_0)$ is concave on
each segment. Its minimum on that segment occurs at an endpoint,
so $\Phi(u,s_0)\le0$ at one of the three points in
\eqref{eq:dimension-lines}.

\begin{samepage}
We now show that at each of these three points, for either choice
of $\gamma$, the quadratic $u\mapsto\Phi(u,s_0)$ is positive for
every real $u$. Its leading coefficient is
$L+6-4(\eta L/\Lambda_v)^2>0$ since $\Lambda_v>31^2-9>2\eta\sqrt L$.
It suffices to prove that the discriminant is negative.
Multiplying it by $-\Lambda_v^2/4$ gives
\[
 \begin{aligned}
 \Psi(v)={}&q_v\big[(L+6)((4v-2)\Lambda_v-4q_v)+4\eta L(6v-L)\big]\\
 &-\tfrac14v^2[6\Lambda_v-L(v-4\eta)]^2.
 \end{aligned}
\]
Put $v_0=48+k/2$ and divide $\Psi(v)$ by $(v-31)(v-v_0)^2$.
In all six cases the quotient is a cubic with leading coefficient
$-9$. Substitution gives lower bounds of $1350$, $15000$ and $0$
for the coefficients of $v^2$, $v$ and $1$, respectively. Thus on
$[31,160]$ the quotient is at least
$-9v^3+1350v^2+15000v\ge v(15000-90v)>0$.
\par\nopagebreak
Write the remainder as $b_2(v-v_0)^2+b_1(v-v_0)+b_0$.
Then $b_0=\Psi(v_0)$, $b_1=\Psi'(v_0)$ and
\[
 b_2=\frac{\Psi(31)-b_0+(v_0-31)b_1}{(v_0-31)^2}.
\]
In all six cases we obtain $b_2>14\cdot10^6$ and
$b_0-b_1^2/(4b_2)>26\cdot10^6$. Thus the remainder has a positive
minimum. Since the divisor is nonnegative on $[31,160]$,
we have $\Psi(v)>0$ throughout this interval. This
contradicts $\Phi(u,s_0)\le0$ and completes the proof of
Proposition~\ref{prop:heads}.\qed
\end{samepage}

\section*{AI use declaration}

ChatGPT 6 (OpenAI) was used to assist with symbolic computations, and ChatGPT 6.3 was used to simplify some proofs and 
improve the exposition.  
The author verified all mathematical content and takes full responsibility
for the manuscript.

\begin{samepage}

\end{samepage}

\end{document}